\documentclass[prx,twocolumn,showpacs,amssymb,superscriptaddress,longbibliography]{revtex4-2}

\usepackage{graphicx}
\usepackage{dcolumn}
\usepackage{bm}
\usepackage{amsmath, amsfonts, amssymb, amsthm, enumerate, physics}
\usepackage{xcolor}

\usepackage{amsbsy}
\usepackage{wasysym}
\usepackage{bbm}
\usepackage{mathrsfs}
\usepackage{color}
\usepackage{hyperref}
\usepackage{braket}
\usepackage[T1]{fontenc}

\newtheorem{theorem}{Theorem}[section]
\newtheorem{corollary}{Corollary}[theorem]
\newtheorem{lemma}[theorem]{Lemma}

\begin{document}

\title{Flavor-incoherent Luttinger liquids from emergent paraparticles}

\author{Chinmay Giridhar}
\affiliation{Department of
Physics and Astronomy, Rice University, 6100 Main Street
Houston, TX 77005, USA}

\author{Vir B. Bulchandani}%
\affiliation{Department of
Physics and Astronomy, Rice University, 6100 Main Street
Houston, TX 77005, USA}%

\date{\today}
\begin{abstract}
Long-standing results in quantum field theory imply that local measurements cannot reveal fundamental quantum particles with $R$-matrix exchange statistics (so-called ``paraparticles'') that differ from bosons or fermions. It was recently pointed out that this restriction does not apply to emergent paraparticle excitations in condensed matter. The simplest known models realizing such emergent paraparticles are the Maassarani-Mathieu spin chains for any spin $S \geq 1$, which exhibit $2S$ distinct paraparticle flavors. We argue that the low-energy effective theory of these spin chains at generic filling fractions is a ``flavor-incoherent Luttinger liquid'', with a charge sector described by conventional Luttinger-liquid physics, which is accompanied by exponentially decaying single-particle correlation functions that reflect the exponential flavor degeneracy of the paraparticle Fermi sea. We show this by deriving (i) a non-trivial generalization of Haldane's bosonization identity for paraparticles (ii) an exact Toeplitz-determinant formula for ground-state single-particle correlation functions of the corresponding spin chains. We further obtain the generalized hydrodynamics of conserved charges that are local in paraparticle operators, such as the number and energy density, and show that this is generically ballistic. We discuss possible consequences of our results for the detection of emergent paraparticles in ultracold atomic systems. 
\end{abstract}

\maketitle


\section{\label{sec:introduction}Introduction}
\subsection{Motivation}
It was long thought that there were only two mathematically consistent possibilities for quantum statistics: bosons and fermions. All known fundamental particles in physics fall into these two categories. For emergent quasiparticles of many-body quantum systems, richer possibilities arise. The best known exceptions to the boson-fermion dichotomy are ``anyons'' in two spatial dimensions, whose existence was first argued on purely theoretical grounds~\cite{leinaas1977theory,wilczek1982quantum} before they were found to describe the emergent quasiparticles of fractional quantum Hall systems~\cite{PhysRevLett.52.1583,PhysRevLett.53.722,Bartolomei_2020,Nakamura2020}. In one dimension, numerous types of exotic particle statistics are possible~\cite{polychronakos1989non,haldane1991spinon,PhysRevLett.67.937,haldane1994physics,q_def_boson_1,q_def_bosons_2,q_def_bosons_3,parafermions_1,parafermions_2,Kundu1999,Batchelor2006,yang2017one,vitoriano2018fractional,Gamayun_2024,Dhar2025}; a familiar example is emergent spinons in spin-$1/2$ antiferromagnets at low temperature, which exhibit ``semionic'' or Haldane exclusion statistics~\cite{PhysRevLett.67.937,haldane1994physics}. However, in three spatial dimensions or higher, particle statistics beyond bosons and fermions, even for emergent quasiparticles, were thought to be impossible until very recently. Although Green hypothesized exceptions to this conventional wisdom as early as 1953~\cite{Green1953} in the form of so-called ``parastatistics'', widely accepted no-go theorems in quantum field theory from the 1970s onwards~\cite{Doplicher1971-1,Doplicher1974-2,Doplicher1972,Buchholz1982,mekonnen2026invariance} seemed to rule out experimental probes that could distinguish Green's parastatistics from ordinary bosons and fermions.


Recent work~\cite{Wang2025,wang2025secretcommunicationgameshierarchy,wang2026_secret_communication_chlng,wang2026rparastatisticsifoundation} has overturned this consensus and renewed interest in particles satisfying parastatistics -- i.e. ``paraparticles'' -- by constructing them explicitly as emergent quasiparticle excitations of spatially local many-body Hamiltonians. It is specifically the emergent and non-local nature of these excitations that allows them to evade the assumptions underlying both old and new no-go theorems~\cite{Doplicher1971-1,Doplicher1974-2,Doplicher1972,Buchholz1982,mekonnen2026invariance}. Meanwhile, independent classifications of particle statistics have predicted partition functions~\cite{Sanchez2024} that can be identical to those arising from emergent paraparticles~\cite{Wang2025,wang2026rparastatisticsifoundation}. In a complementary development, quasiparticles obeying Green's parastatistics have been proposed to emerge in condensed matter systems as a consequence of spontaneous symmetry breaking~\cite{flat_band_Parafermions,zhou2025emergentgoldstoneflatbands}. Predicting the physics of multiple particles satisfying Green's parastatistics moreover poses a non-trivial challenge in its own right~\cite{STOILOVA2020126421,Toppan_2021}. In the remainder of this paper, we will follow Refs.~\cite{Wang2025,wang2026rparastatisticsifoundation} in referring to excitations obeying $R$-matrix parastatistics, in the sense of Eqs.~\eqref{EQ:ppc1} and \eqref{EQ:ppc2}, simply as ``paraparticles''. See Ref.~\cite{wang2026rparastatisticsifoundation} for a detailed discussion of how such paraparticles differ from earlier proposals for parastatistics, including Green's original definition~\cite{Green1953}.

As a consequence of this long historical neglect of paraparticles, physicists' theoretical understanding of them is currently extremely limited. In particular, the field-theoretic frameworks that condensed-matter physicists typically~\cite{sachdev2011quantum,altland2006condensed} use to understand low-energy physics are largely yet to be discovered in the context of paraparticles, even at the level of the Feynman path integral. This in turn makes it difficult to make experimentally testable predictions that would result in a conclusive demonstration of paraparticle statistics. For example, without a systematic understanding of paraparticle field theories, it is difficult to predict which experimental imperfections might be relevant or irrelevant in the sense of quantum field theory, and thereby predict the experimental conditions needed to maintain stable phases of matter with emergent paraparticles. Similarly, field-theoretic approaches typically predict a degree of universality in low-temperature dynamics~\cite{Damle_1997}, which might provide an experimental ``smoking gun'' for paraparticle statistics that is currently lacking. 

We note that conventional equilibrium thermodynamic properties, such as heat capacities, seem less well-suited to diagnosing emergent paraparticles than non-equilibrium probes, in the sense that the thermodynamic properties of paraparticles mostly exhibit quantitative, rather than qualitative, deviations from ordinary fermions~\cite{Wang2025}. Thus there is a strong experimental case for developing a systematic understanding of the low-energy effective field theories and dynamical behaviors arising from emergent paraparticles. Quantum field theory further provides the following fundamental motivation for pursuing this line of inquiry, given the prominent no-go theorems that were long believed to rule out observable paraparticle statistics~\cite{Doplicher1971-1,Doplicher1974-2}: how might effective field theories of emergent paraparticles enrich our notions of what constitutes a consistent quantum field theory?

\subsection{Overview of results}
\begin{figure*}[t]
\centering
\includegraphics[width=0.99\linewidth]{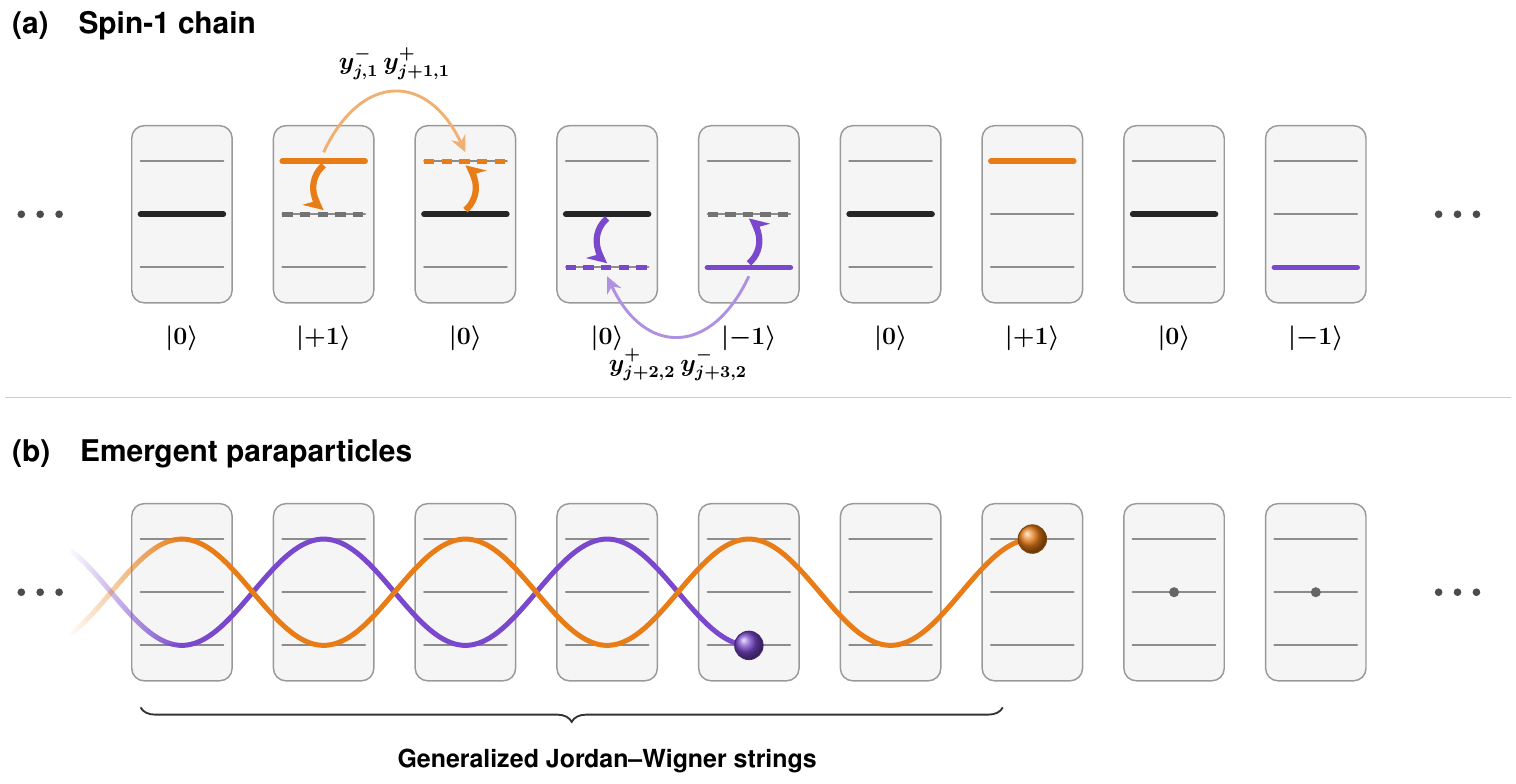}
\caption{Schematic illustration of the spin-$1$/SU(3)/qutrit Maassarani-Mathieu chain~\cite{maassarani1998n} that hosts emergent Example 3 paraparticles~\cite{Wang2025} \textbf{(a)} illustration of the nearest-neighbor hopping processes between three-level systems that define the spin-$1$ MM Hamiltonian, acting on the pure product state indicated by the kets, \textbf{(b)} illustration of how paraparticle statistics emerge from a non-trivial generalization of the Jordan-Wigner transformation.}
\label{fig:schematic}
\end{figure*}
Motivated by such questions, this paper systematically derives the low-energy physics of the simplest Hamiltonians that are known to host emergent paraparticles. We thus focus on the simplest non-trivial case of parastatistics introduced by Wang and Hazzard in Ref.~\cite{Wang2025}, which we refer to as ``Example 3 paraparticles''~\cite{Wang2025,villegas_bosonization,schuricht_sirker}, in one spatial dimension. Remarkably, the local Hamiltonians that realize Example 3 paraparticles in one dimension turn out to coincide with the integrable spin chains introduced several decades ago by Maassarani and Mathieu~\cite{maassarani1998n} (MM), who characterized them as ``$\mathfrak{su}(d)$ XX models'', where $d$ denotes the onsite Hilbert-space dimension and $d=2$ recovers the usual~\cite{lieb1961two} spin-1/2 XX model. Throughout this paper, we will refer to these models as ``Maassarani-Mathieu spin chains'' when $d \geq 3$, or more briefly as ``MM chains''. Since we are motivated by potential experimental realizations of these models with pseudospins constructed from the internal states of atoms and molecules~\cite{Boll2016,Parsons2016,Hilker2017,Sundar2018,Sundar2019,Sylvian2019,bragg_spectroscopy_paper}, we find it simplest to parameterize the MM chains in terms of the pseudospin quantum number $S \geq 1$ at each site (thus $d=2S+1$). See Fig.~\ref{fig:schematic} for a schematic illustration of how these models are defined microscopically and Section~\ref{sec:spin_model_and_JWT_details} for explicit definitions.

The results of Ref.~\cite{Wang2025} imply that spin-$S$ Maassarani-Mathieu chains are equivalent to non-interacting paraparticles with $m=2S$ flavors, via a non-trivial matrix-product-operator (MPO) generalization of the Jordan-Wigner transformation. Thus paraparticles are emergent quasiparticles of MM chains in the same sense that spinless fermions are emergent quasiparticles of spin-$1/2$ XX chains~\cite{lieb1961two}. Moreover, some of these models are simple enough that their preparation and characterization falls within the scope of current analog quantum simulation experiments~\cite{Boll2016,Parsons2016,Hilker2017,Sundar2018,Sundar2019,Sylvian2019,bragg_spectroscopy_paper}, with a three-site, spin-$1$ MM chain reported very recently in a lattice of superconducting qubits~\cite{kim2026analogquantumsimulationparaparticle}.

The spin-1 MM chain has long~\cite{gohmann1998fermionic} been known to be closely connected to the infinitely repulsive ($U \to \infty$) limit of the 1D Fermi-Hubbard chain~\cite{OgataShiba1990,izergin1998temperature,essler2005one}. Indeed, the paraparticle algebra that underlies the solubility of the spin-$1$ MM chain was written down explicitly in the context of the Fermi-Hubbard chain~\cite{mishra1991algebra,mishra2001quantumfieldtheoryorthofermions} and its continuum limit appeared even earlier as the algebra of Faddeev-Zamolodchikov operators for the infinitely repulsive Yang-Gaudin model~\cite{berkovich1987correlation,berkovich1991temperature}. More recently, it has been pointed out~\cite{pozsgay2021integrable} that spin-$1$ MM chains capture the physics of the spin-$1/2$ XXZ chain in the Ising or ``folded'' limit of infinite anisotropy ($\Delta \to \infty$) ~\cite{Fagotti_2014,Yang_2020,Zadnik_2021,Zadnik_20212}. From this perspective, the solubility of quadratic paraparticle Hamiltonians~\cite{Wang2025} provides a novel intuition for why these strongly interacting limits of textbook Hamiltonians admit non-interacting effective descriptions~\cite{essler2005one,kumar2009exact,Nocera_2018,Zhang_2018,Tartaglia_2022,Gamayun_2023}, which differs from the traditional explanation in terms of spin-charge decoupling~\cite{OgataShiba1990}: they realize a free paraparticle gas.

This close connection between emergent paraparticles and the infinitely repulsive Fermi-Hubbard chain further provides a clue to the low-energy physics of the Maassarani-Mathieu spin chains. Whereas typical one-dimensional metals at low temperature exhibit a ``Luttinger liquid''~\cite{Haldane1981,schulz1993interactingfermionsdimensionweak,Giamarchi2004QuantumPI} phase, characterized by ballistic propagation of spin and charge at generically distinct velocities, this conventional picture can break down in the strongly repulsive regime of Fermi-Hubbard chains. Instead, the latter can exhibit a ``spin-incoherent Luttinger liquid''~\cite{cheianov2004nonunitary,fiete_balents_incoherent_luttinger_prl,Fiete2007} phase, whereby charge degrees of freedom are frozen, but spin degrees of freedom are incoherent and give rise to spin-spin correlations that decay exponentially in space. One of our main results is to show how emergent paraparticles yield a simple solvable model for incoherent-Luttinger-liquid physics, which is arguably more explicit than pioneering previous approaches based on the Bethe ansatz~\cite{berkovich1991temperature,cheianov2004nonunitary} and counting world-lines in a first-quantized path integral~\cite{fiete_balents_incoherent_luttinger_prl}.

Specifically, we show that the MM chains exhibit conventional Luttinger-liquid-like correlations in their charge sector, but correlations in their flavor sector that decay exponentially in space. An important distinction between conventional spin-incoherent Luttinger liquids and the low-energy effective theory of the MM chains is that for the latter, it is the number of paraparticle flavors $m=2S$, rather than the Hilbert-space dimension associated with individual spins $d=2S+1$, that determines the ``superuniversal''~\cite{Fiete2007} decay of correlation functions. We therefore refer to the low-energy effective theory of the MM chains as a ``flavor-incoherent Luttinger liquid'', since it appears to be analogous to a bosonic~\cite{Cheianov_2005,P_u_2019} spin-incoherent Luttinger liquid in all respects other than its physical origin.

Establishing this unusual low-energy physics requires a certain amount of technical work that forms the bulk of this paper. A significant obstacle is the absence of conventional field-theory methods for treating paraparticle Hamiltonians. We instead resort to a classic technique in one-dimensional physics that sidesteps the need for a paraparticle path integral entirely, namely Haldane's constructive bosonization~\cite{Haldane1981,constructive_bosonization}. (This should be contrasted with the older, field-theoretic approach to bosonization, which is more conveniently formulated in terms of a paraparticle path integral~\cite{inprep}.) Rather remarkably, we find that a free parameter in Jacobi's triple-product identity~\cite{hardy1979introduction}, which is set to unity in Haldane's justification for bosonization as a microscopic equivalence between partition functions~\cite{Haldane1981}, provides precisely the flexibility that is needed to establish a Haldane-type bosonization identity for paraparticles. In contrast to conventional bosonization, for which each set of fermionic occupation numbers defines a unique bosonic vacuum, we find that non-interacting and linearly dispersing paraparticles are equivalent to free bosons augmented by a choice of exponentially many degenerate vacuum states, which reflect the flavor symmetry of the corresponding paraparticles. Generalizing Haldane's identity requires us to regulate this exponential flavor degeneracy, as we discuss further in Section~\ref{sec:bosonization}. 

We note that recent work argued for emergent Luttinger liquid physics in Example 3 paraparticles with $m=2$ flavors~\cite{villegas_bosonization}. While we agree with the conclusions of Ref.~\cite{villegas_bosonization} as far as the particle density is concerned, that work did not establish a microscopic equivalence between paraparticle and boson Hilbert spaces and also claimed that a bosonization identity was only valid at low temperatures. Here, we reach a different conclusion, namely that by appropriately regulating the divergences arising from flavor symmetry, bosonization holds at all temperatures and therefore reflects an exact equivalence between linearly dispersing Example 3 paraparticles and free bosons, for any number of flavors $m$. To the best of our knowledge, this is the first explicit construction of a paraparticle field theory from a standard (i.e. bosonic or fermionic) free field theory, which complements recent microscopic arguments for an emergent conformal field theory with central charge $c=1$ in low-temperature MM chains~\cite{schuricht_sirker}.

The paper is structured as follows. In Section~\ref{sec:spin_model_and_JWT_details}, we briefly review paraparticles and their second quantization. We next introduce the spin-$S$ Maassarani-Mathieu chains studied in this work and their mapping to non-interacting paraparticles. In Section~\ref{sec:bosonization}, we obtain a bosonic low-energy effective field theory for the resulting paraparticle chains via constructive bosonization. The key technical step is a non-trivial generalization of Haldane's bosonization identity. In Section \ref{sec:exactspin}, we shift our attention to the experimentally relevant flavor-flavor correlation functions of the underlying spin chains, and compute these exactly in the static, zero-temperature limit. A non-trivial complication compared to e.g. the spin-$1/2$ XX chain~\cite{lieb1961two} is that the Jordan-Wigner transformation from paraparticles to spins is not straightforward to invert. Upon doing so, we find that the asymptotic decay of these correlation functions changes from power-law (for the spin-$1/2$ XX chain) to exponential (for MM chains). We interpret this exponential decay of correlations as a signature of a conjectural ``flavor-incoherent Luttinger-liquid'' phase of matter. Finally, in Section \ref{sec:hydro}, we construct a Wigner operator for paraparticles and point out that this implies ballistic transport as a generic feature of translation-invariant, non-interacting paraparticle lattice models. We conclude by discussing possible theoretical and experimental consequences of our results.

\section{Emergent paraparticles in Maassarani-Mathieu spin chains}
\label{sec:spin_model_and_JWT_details}
\subsection{Review of parastatistics}
\label{subsec:introreview}
Let us first briefly review the main facts about quantum parastatistics from Ref.~\cite{Wang2025} that we will need. Consider a many-body quantum wavefunction for $N$ identical particles, with $m$ internal degrees of freedom per particle specified by a multi-index $I$. Denote the vector of particle positions by $\mathbf{x} = (\mathbf{x}_1,\mathbf{x}_2,\ldots,\mathbf{x}_N)$ and let $\sigma_j$ be the transposition that swaps the $j$th and $(j+1)$th elements of this list. These particles exhibit quantum parastatistics if there exist so-called $R$-matrices $(R_j)^{I}_J$ such that~\cite{Wang2025}:
\begin{enumerate}
    \item exchanging particles $j$ and $j+1$ is equivalent to acting by an $R$-matrix, i.e.
\begin{equation}
\label{EQ:ppdefn}
\Psi^I(\sigma_j(\mathbf{x})) = \sum_{J} (R_j)^{I}_J \Psi^J(\mathbf{x}), 
\end{equation}
\item the $R$-matrices $\{R_j\}_{j=1}^{N-1}$ generate a representation of the permutation group $S_N$.
\end{enumerate}
The latter condition in particular implies that $R_j^2 = \mathbbm{1}$, which is not generally satisfied by anyons and distinguishes parastatistics from them. Following Ref.~\cite{Wang2025}, we will refer to particles satisfying Eq. \eqref{EQ:ppdefn} as ``paraparticles''.

A remarkable feature of paraparticles is that they admit analytically tractable and non-interacting Hamiltonians, akin to the more familiar free-boson and free-fermion Hamiltonians that provide the foundation for our understanding of interacting quantum systems. We emphasize that this distinguishes paraparticles from other kinds of generalized statistics even in one dimension, for which constructing explicitly non-interacting formulations of models that are known to be equivalent to non-interacting anyons, such as the quantum Calogero and Haldane-Shastry models, poses a long-standing theoretical challenge~\cite{polychronakos1989non,haldane1991spinon,talstra1997creation}. (For a fuller account of the differences between paraparticles and previous proposals for exotic quantum statistics, including paraparticles' defining feature of ``local indistinguishability'', see Ref.~\cite{wang2026rparastatisticsifoundation}.)

Such non-interacting Hamiltonians are most simply expressed as quadratic Hamiltonians in second-quantized paraparticle operators $\hat{\psi}^{\pm}_{j,a}$, where $j=1,2,\ldots,N$ is the site index and $a=1,2,\ldots,m$ is the internal flavor index. In this formulation, the type of parastatistics is specified by a single $m^2$-by-$m^2$ matrix $R^{ab}_{cd}$ such that~\cite{Wang2025}
\begin{align}
\label{EQ:ppc1}
\hat{\psi}^{-}_{i,a}\hat{\psi}_{j,b}^+ &= \sum_{c,d} R^{ac}_{bd} \hat \psi_{j,c}^+ \hat \psi^{-}_{i,d} + \delta_{ab}\delta_{ij},\\
\label{EQ:ppc2}
\hat{\psi}_{i,a}^+\hat{\psi}_{j,b}^+ &= \sum_{c,d}R^{cd}_{ab} \hat{\psi}^+_{j,c}\hat{\psi}^+_{i,d},
\end{align}
and we will restrict our attention to unitary $R$-matrices, for which the paraparticle creation and annihilation operators, given by $\hat{\psi}_{i,a}^+$ and $\hat{\psi}^-_{i,a}$ respectively, may be chosen to be Hermitian conjugates of one another.

The solubility of quadratic paraparticle Hamiltonians originates from the fact that non-overlapping, flavor-symmetric paraparticle bilinears, $\hat{e}_{ij} := \sum_{a=1}^m \hat \psi^{+}_{i,a}\hat{\psi}^-_{j,a}$ mutually commute, $[\hat{e}_{ij},\hat{e}_{kl}] = 0$ when $\{i,j\}\cap \{k,l\}=\emptyset$. In particular, this implies that the generalized occupation-number operators ${ \hat{n}_i := \hat{e}_{ii} = \sum_{a=1}^m \hat{\psi}^{+}_{i,a}\hat{\psi}^{-}_{i,a}}$ satisfy the algebra
\begin{equation}
[\hat{n}_i,\hat{n}_j]=0, \quad i,j=1,2\ldots,N,
\end{equation}
which in turn implies an extensive number of mutually commuting, local conservation laws for quadratic Hamiltonians of the form $\hat{H} = \sum_{i=1}^N \varepsilon_i \hat{n}_i$, for any $\varepsilon_i \in \mathbb{R}$.

In order to interpret these Hamiltonians further, we must specify a Hilbert space. In the remainder of this paper, we fix the $R$-matrix to be $R^{ab}_{cd} = - \delta_{ac}\delta_{bd}$ and the number of flavors $m \geq 2$, corresponding to Example 3 of Ref.~\cite{Wang2025}. We will refer to the resulting excitations as ``Example 3 paraparticles''. We note that this $R$-matrix is fundamentally distinct from both bosons ($R = \delta_{ad}\delta_{bc}$) and fermions ($R = -\delta_{ad}\delta_{bc}$) when $m \geq 2$, with $m=1$ recovering fermions. This is immediately apparent from the commutation relations that result in Eqs.~\eqref{EQ:ppc1} and~\eqref{EQ:ppc2}, which read
\begin{align}
& \hat{\psi}^{-}_{i,a} \hat{\psi}^{+}_{j,b} = \delta_{ab} \left( \delta_{ij} - \sum_{c=1}^m \hat{\psi}^+_{j,c} \hat{\psi}^-_{i,c} \right), \label{EQ:parastatistical_CRs_1} \\
& \hat{\psi}^{+}_{i,a} \hat{\psi}^+_{j,b} = - \hat{\psi}^{+}_{j,a} \hat{\psi}^+_{i,b}. \label{EQ:parastatistical_CRs_2}
\end{align}
In the special case of two flavors, $m=2$, these recover precisely the ``orthofermionic'' commutation relations obtained previously by Mishra and Rajasekaran in 1991, in the context of the $U \to \infty$ limit of the 1D Fermi-Hubbard model~\cite{mishra1991algebra,mishra2001quantumfieldtheoryorthofermions}. The continuum limit of this algebra appeared in the literature even earlier, in Berkovich and Lowenstein's 1987 treatment of Faddeev-Zamolodchikov quasiparticle creation and annihilation operators for the infinitely repulsive Yang-Gaudin model~\cite{berkovich1987correlation}.

We next define a vacuum state such that $\hat \psi^{-}_{j,a} |0\rangle = 0$ for all $j$, $a$. Then these commutation relations uniquely specify~\cite{Wang2025} the action of the paraparticle creation and annihilation operators on the $(m+1)^N$-dimensional Hilbert space spanned by Fock states
\begin{equation}
|\Psi\rangle = \hat{\psi}^+_{i_1,a_1}\hat{\psi}^+_{i_2,a_2}\ldots \hat{\psi}^+_{i_M,a_M}|0\rangle,
\end{equation}
with $0 \leq M \leq N$ and $1 \leq i_1 < i_2 < \ldots < i_M \leq N$. 

Finally, we note that for a single site $i$, the spectrum of the occupation number operator $\hat{n}_i$ consists of a single $0$ eigenvalue and an $m$-fold degenerate $1$ eigenvalue, corresponding to the $m$ distinct flavors that can singly occupy site $i$. In particular, the average occupation number in the thermal state $\hat{\rho}_i = e^{\beta(\varepsilon_i-\mu)\hat{n}_i}/\mathcal{Z}_i$ is given by
\begin{equation}
\label{EQ:eq_occ}
\langle \hat{n}_i \rangle_{\beta,\mu} = \frac{m}{m+e^{\beta(\varepsilon_i-\mu)}},
\end{equation}
with associated partition function $\mathcal{Z}_i = 1 + m e^{-\beta(\varepsilon_i-\mu)}$. For quadratic Hamiltonians $\hat{H} = \sum_{i=1}^N \varepsilon_i \hat{n}_i$ with particle number operator $\hat{N} = \sum_{i=1}^N \hat{n}_i$, the grand canonical partition function factorizes as for free fermions and bosons, i.e. $\mathcal{Z} = \mathrm{tr}[e^{-\beta(\hat{H}-\mu\hat{N})}] = \prod_{i=1}^N \mathcal{Z}_i$, see Ref.~\cite{wang2026rparastatisticsifoundation} for further details. Eq. \eqref{EQ:eq_occ} in turn implies a notion of ``paraparticle Fermi energy'', $\mathcal{E}_F = \lim_{T\to 0} \mu$, and a corresponding notion of ``paraparticle Fermi sea'' $\varepsilon_i < \mathcal{E}_F$, just as for free fermions~\cite{villegas_bosonization}. We note that occupation numbers of the form Eq.~\ref{EQ:eq_occ} with $m=2$ appeared in the earliest treatments of strongly repulsive Fermi gases~\cite{berkovich1987correlation,izergin1998temperature}, where they have been interpreted as a signature of Haldane exclusion statistics~\cite{vitoriano2018fractional}. This concludes our brief overview of paraparticles.

\subsection{Maassarani-Mathieu spin chains}
We now introduce the microscopic lattice models that will provide the main focus of this work. These spin-$S$ chains were proposed in Ref.~\cite{Wang2025} as lattice models with emergent Example 3 paraparticles and studied further in Ref.~\cite{schuricht_sirker}. The fact that they coincide with the $\mathfrak{su}(d)$ XX chains introduced by Maassarani and Mathieu (Eq. 4.1 of Ref.~\cite{maassarani1998n}) when the local Hilbert space dimension $d=2S+1$ appears to have escaped notice until now.

To define these models, let us fix a spin quantum number $S \geq 1$ and label the $\hat{S}^z$ eigenstates or pseudospin degrees of freedom at each site arbitrarily as $\{|0\rangle,|1\rangle,\ldots,|2S\rangle\}$. Here $|0\rangle$ plays the role of a vacuum or reference state. We now define raising and lowering operators $\hat{y}^{\pm}_{a}$ that excite this vacuum state to each of $m=2S$ possible ``flavors'' $a = 1,2,\ldots,m$, namely 
\begin{align}
\label{EQ:yplus}
\hat{y}_{a}^+ &:= \ket{a}\bra{0},\\
\label{EQ:yminus}
\hat{y}_{a}^- &:= \ket{0}\bra{a}.
\end{align}
For $N$ such spins, we define the ``spin-$S$ Maassarani-Mathieu chain'' to be the Hamiltonian
\begin{equation}
    \label{EQ:spin_chain}
   \hat H = -J\sum_{j=1}^{N-1} \sum_{a=1}^m \left( \hat{y}^+_{j,a} \hat{y}^-_{j+1,a} + \hat{y}^+_{j+1,a}\hat{y}^-_{j,a} \right),
\end{equation}
where $y^{\pm}_{j,a}$ are the flavor ladder operators acting at site $j$ such that $[\hat y^{\pm}_{j,a} , \hat y^{\pm}_{j',b}] = 0$ whenever $j \neq j'$, and we restrict our attention to open boundary conditions for simplicity. (See Ref.~\cite{schuricht_sirker} for a discussion of the Hilbert-space structure with periodic boundary conditions.)

Taking $S=1/2$ in the above definitions recovers the usual spin-$1/2$ XX model with a single ``paraparticle flavor'' $m=1$ that corresponds to free spinless fermions. For $S \geq 1$, the number of paraparticle flavors $m \geq 2$, providing a non-trivial realization of Example 3 paraparticles~\cite{Wang2025}. In particular, for $m \geq 2$, $\hat y^{\pm}$ are \textit{not} the usual ladder operators defining the $(2S+1)$-dimensional representation of $\mathfrak{su}(2)$. Rather, these Hamiltonians form an $\mathfrak{su}(2S)$-symmetric combination of operators in the fundamental representation of $\mathfrak{su}(2S+1)$~\cite{maassarani1998n}. From the viewpoint of experimental realizations, the formulation in terms of pseudospins as in Eqs.~\eqref{EQ:yplus}-\eqref{EQ:spin_chain} is perhaps more intuitive. See Fig.~\ref{fig:schematic} for an illustration.

Eq. \eqref{EQ:spin_chain} can be mapped exactly to a quadratic Hamiltonian of Example 3 paraparticles, as defined in Eqs.~\eqref{EQ:parastatistical_CRs_1} and~\eqref{EQ:parastatistical_CRs_2}. This is achieved by Wang and Hazzard's MPO generalization~\cite{Wang2025} of the Jordan-Wigner transformation, which reads
\begin{equation}
\label{EQ:paraparticle_JWT_Wang}
    \hat \psi^{+}_{j,a} = \sum_{b_1,...,b_{j-1}=1}^m T^+_{1,a b_1} T^+_{2,b_1 b_2} \ldots T^+_{j-1,b_{j-2} b_{j-1}} \hat y^+_{j,b_{j-1}},
\end{equation}
where the tensors $T$ are defined as
\begin{equation}
    \label{EQ:T+_tensor_Wang}
    T^{+}_{j,ab} := - [\hat y^+_{j,a} , \hat y^-_{j,b}]
\end{equation}
and $T^{-}_{j,ab} := [y^-_{j,a},y^+_{j,b}] = (T^+_{j,ab})^\dagger$ at each site. Applying this mapping to the right-hand side of
\begin{equation}
\label{EQ:paraparticle_spin_chain}
\hat{H} = -J\sum_{j=1}^{N-1} \sum_{a=1}^m \left( \hat{\psi}^{+}_{j,a} \hat{\psi}^{-}_{j+1,a} + \hat{\psi}^{+}_{j+1,a} \hat{\psi}^{-}_{j,a} \right),
\end{equation}
together with the tensor contraction rule $\sum_{a=1}^m T^+_{j,ap} T^-_{j,aq} = \delta_{pq} \hat{\mathbbm{1}}$ and the identity $\hat{y}_{j,a}^+T^-_{j,ab} = \delta_{ab}\hat{y}_{j,a}^+$, demonstrates that this is precisely the MM spin chain, i.e. the Hamiltonians in Eqs.~\eqref{EQ:spin_chain} and~\eqref{EQ:paraparticle_spin_chain} are identical.

We phrase the equivalence between spins and paraparticles in this indirect way because the MPO Jordan-Wigner transformation from spins to paraparticles Eq.~\eqref{EQ:paraparticle_JWT_Wang} is non-trivial to invert, unlike its fermionic counterpart. A technical tool that we develop in this paper is the inverse mapping from paraparticles to spins, which is derived in Appendix~\ref{app:inverting_JWT}. To state it, define a linear superoperator $\mathcal{M}_j$ that acts on operators $\hat{O}$ as
\begin{equation}
    \label{EQ:M_j_definition}
    \mathcal{M}_j[\hat O] =  \hat O (\hat{\mathbbm{1}} - \hat n_j) + \sum_{a=1}^m \hat{\psi}^{+}_{j,a} \hat O \hat \psi^{-}_{j,a},
\end{equation}
where $\hat{n}_j$ is the occupation number at site $j$ defined above. We prove in Appendix \ref{app:inverting_JWT} that 
\begin{equation}
\label{EQ:spins_in_terms_of_paraparticles}
    \hat y^+_{j,a} = \mathcal{M}_1[ \mathcal{M}_2[ \ldots \mathcal{M}_{j-1}[ \hat \psi^{+}_{j,a} ] \ldots ] ].
\end{equation}
Eqs. \eqref{EQ:M_j_definition} and \eqref{EQ:spins_in_terms_of_paraparticles} generalize the usual Jordan-Wigner representation of spin-$\frac{1}{2}$ operators in terms of spinless fermions.

Finally, we can diagonalize Eq.~\eqref{EQ:paraparticle_spin_chain} by a Fourier sine transform $\hat \psi^{+}_{j,a} = \sqrt{\frac{2}{N+1}} \sum_{k} \sin{(kj)}\hat{\psi}^{+}_{k,a}$, where summation is over $k \in \{\frac{n \pi}{N+1}\}_{n=1}^N$ and $\hat \psi^{\pm}_{k,a}$ denote the corresponding Fourier-space paraparticle operators. In terms of these operators and their occupation numbers $\hat{n}_k := \sum_{a=1}^m \hat{\psi}^+_{k,a} \hat{\psi}^-_{k,a}$, the Maassarani-Mathieu chains take the simple diagonal form~\cite{Wang2025}
\begin{equation}
    \hat{H} = \sum_{k} \varepsilon_0(k)\hat{n}_k,
\end{equation}
where the single-particle dispersion relation $\varepsilon_0(k) = - 2 J \cos{k}$.


\section{\label{sec:bosonization}Constructive bosonization of Example 3 paraparticles}

It is well understood that the low-energy physics of metals in one spatial dimension can be described in terms of bosonic particle-hole excitations near the Fermi surface, which realize a so-called ``Luttinger liquid'' phase of matter~\cite{Haldane1981,schulz1993interactingfermionsdimensionweak,Giamarchi2004QuantumPI}. At a mathematical level, this equivalence between one-dimensional fermions and bosons is justified by Haldane's bosonization identity~\cite{Haldane1981}, which is an equality between the partition functions of non-interacting, linearly dispersing fermions and a corresponding non-interacting bosonic theory. In contrast to earlier, field-theoretic approaches to bosonization, Haldane's ``constructive''~\cite{constructive_bosonization} approach gives rise to a precise equivalence of operators between these fermionic and bosonic theories, providing a solid foundation for introducing physically realistic perturbations such as interactions and disorder~\cite{Giamarchi2004QuantumPI}.

This naturally raises the question of whether one-dimensional paraparticles admit a bosonic effective description. It was recently shown that for suitable choices of $R$-matrix, density waves of paraparticles could indeed exhibit bosonic statistics~\cite{villegas_bosonization}. However, that analysis was limited to $m=2$ paraparticle flavors and additionally argued that bosonization of linearly dispersing Example 3 paraparticles gave rise to an approximate Haldane identity, which was exact only at zero temperature and whose accuracy worsened with increasing temperature. Here, we revisit this analysis for Example 3 paraparticles with any number of flavors $m \geq 2$. In contrast to previous results, we find that a suitable asymptotic statement of Haldane's identity holds at \emph{all} temperatures. We attribute this discrepancy with Ref.~\cite{villegas_bosonization} to the details of the bosonization scheme pursued in that work, which results in distinct partition functions from those obtained here. 

One subtlety that arises for Example 3 paraparticles compared to fermions is that in order to obtain an equivalence between the paraparticle and bosonic partition functions, we must regulate a divergence arising from the paraparticles' flavor degeneracy. This procedure yields an asymptotic equality between the two partition functions as a corollary of Jacobi's triple-product identity~\cite{hardy1979introduction}. We corroborate this finding with an explicit construction of paraparticle creation and annihilation operators in terms of suitable bosonic and number-changing operators. In conjunction with our partition-function identity, this establishes constructive bosonization~\cite{constructive_bosonization} for Example 3 paraparticles. 

\subsection{Paraparticle Luttinger model}
Let us first review the standard physical arguments that motivate the Luttinger model for fermions~\cite{Haldane1981,schulz1993interactingfermionsdimensionweak,Giamarchi2004QuantumPI}, which are largely unchanged for paraparticles~\cite{villegas_bosonization}. For concreteness, consider a ring of $N$ Example 3 paraparticles $\hat{\psi}_{j,\eta}$, satisfying the commutation relations Eqs.~\eqref{EQ:parastatistical_CRs_1} and ~\eqref{EQ:parastatistical_CRs_2}. It will be useful to introduce a lattice spacing $a_0$, so that the length of the ring $L := Na_0$. We assume a general boundary condition $\hat{\psi}^-_{N+1,\eta} \equiv e^{i \pi \delta_b}\hat{\psi}^-_{1,\eta}$ parameterized by $\delta_b \in [0,2)$. We also assume that the Hamiltonian is number conserving, non-interacting and lattice-translation invariant. In terms of lattice paraparticle operators, paraparticle quantum fields can be defined by interpolation $\hat{\psi}_{\eta}^+(x=ja_0) := \frac{1}{\sqrt{a_0}} \hat{\psi}^+_{j,\eta}$. Using these to define Fourier transformed paraparticle modes
\begin{equation}
\label{EQ:psi_fourier_modes}
\hat{\psi}_{\eta}^+(x) = \frac{1}{\sqrt{L}}\sum_{k} e^{i k x} \hat \psi^{+}_{k,\eta}
\end{equation}
yields a diagonal Hamiltonian of the form
\begin{equation}
\label{EQ:hamiltonian_apbc}
    \hat{H} = \sum_{k} \varepsilon(k)\sum_{\eta} \hat \psi^{+}_{k,\eta} \hat \psi^{-}_{k,\eta}. 
\end{equation}
Here the boundary condition demands that $e^{ikL} = e^{-i\pi\delta_b}$, and consequently that $k = 2\pi (m-\delta_b/2)/L$ for integers $m \in \mathbb{Z}$. For the Fourier sums, we choose $N$ such allowed $k$ points in the first Brillouin zone $k \in [-\pi/a_0,\pi/a_0)$. We make no particular assumptions on the dispersion $\varepsilon(k)$, but it is simplest to assume that it has the same qualitative properties as the tight-binding dispersion discussed above, i.e. that $\varepsilon(k)$ is even in $k$, has a characteristic bandwidth of order $J$ and two Fermi points $\varepsilon(-k_F) = \varepsilon(k_F) = \mu$ for generic chemical potentials $\mu$ within the bandwidth, where $k_F > 0$.

Just as for fermions, we expect the low-energy physics of the Hamiltonian Eq. \eqref{EQ:hamiltonian_apbc} for generic values of $\mu$ to be captured by the physics in the vicinity of the Fermi points. That is, for $\mu$ within the bandwidth and for temperatures $k_BT \ll J$ that are much smaller than the bandwidth, we expect the physics of Eq.~\eqref{EQ:hamiltonian_apbc} to be dominated by the linear part of the dispersion, with
\begin{align}  
\varepsilon(k) &= \mu + v_F(k-k_F),\quad k \approx k_F, \\
\varepsilon(k) &= \mu -v_F(k+k_F),\quad k \approx -k_F,
\end{align}
where the Fermi velocity $v_F := \varepsilon'(k_F)$ and we have set $\hbar = 1$. Using $s=\pm 1$ (which we will also write as $s = R/L$) to label the right and left Fermi points $k=sk_F$, these considerations motivate the Luttinger-like~\cite{luttinger1963exactly} effective Hamiltonian
\begin{equation}
\label{eq:effH}
\hat{H}_{\mathrm{eff}} = \sum_{s,k} sv_F(k-sk_F) :\sum_{\eta}\psi^{+}_{k,\eta} \hat \psi^{-}_{k,\eta}:
\end{equation}
as a model for the low-energy physics of Eq.~\eqref{EQ:hamiltonian_apbc} at chemical potential $\mu = \varepsilon(k_F)$. Here the summation is assumed to be over a small and symmetric interval of $k$-points $|k-sk_F| \leq \Lambda \ll k_F$ about each Fermi point and normal ordering is performed relative to the zero-temperature state at chemical potential $\mu$ as usual~\cite{Haldane1981}. Throughout this paper, normal ordering is performed after summation over flavors to indicate that its definition is independent of the (possibly mixed) ground state relative to which normal ordering is performed. 

To proceed further, we write $\hat{\psi}^+_{p,s,\eta} = \hat{\psi}^+_{s(k_F+p),\eta}$ for operators in the vicinity of each Fermi point. The final step in obtaining a Luttinger model for paraparticles is to pass to the continuum limit $N \to \infty, \, a_0 \to 0$ with $L=Na_0$ fixed, and treat the left and right Fermi points as decoupled regardless of the value of $\Lambda$. By analogy with Eq.~\eqref{eq:effH}, this motivates the ``paraparticle Luttinger Hamiltonian''
\begin{equation}
\label{eq:paraparticleLM}
\hat{H}_{\mathrm{PL}} = \sum_{s=R,L}  \sum_{|p|\leq\Lambda} v_F p :\sum_{\eta=1}^m\hat{\psi}^+_{p,s,\eta}\hat{\psi}^-_{p,s,\eta}:,
\end{equation}
where the operators $\hat{\psi}^{\pm}_{p,s,\eta}$ are now defined by their paraparticle commutation relations
\begin{align}
\label{EQ:linearized_bands_CRs_mp}
    \hat \psi^{-}_{p,s ,\eta} \hat \psi^{+}_{p',s', \eta'} &= \delta_{\eta\eta'} \left( \delta_{ss'} \delta_{pp'}  - \sum_{\nu=1}^m \hat \psi^{+}_{p',s', \nu} \hat \psi^{-}_{p,s, \nu}  \right), \\ \label{EQ:linearized_bands_CRs_pp}
    \hat \psi^{+}_{p,s,\eta} \hat \psi^{+}_{p',s',\eta'} &= - \hat \psi^{+}_{p',s',\eta} \hat \psi^{+}_{p,s,\eta'},
\end{align}
and the allowed values of $p$ are the discrete points in the interval $[-\Lambda,\Lambda]$ that are consistent with the boundary conditions. For simplicity, we henceforth assume that $k_F$ is commensurate, i.e. that $k_FL \in 2 \pi \mathbb{Z}$, and fix antiperiodic boundary conditions $\delta_b=1$ to avoid any possible complications arising from zero modes.

We remind the reader that as usual for bosonization~\cite{constructive_bosonization}, the Hamiltonian specified by Eqs.~\eqref{eq:paraparticleLM}-\eqref{EQ:linearized_bands_CRs_pp} is \emph{not} to be regarded as an exact rewriting of Eq.~\eqref{EQ:hamiltonian_apbc}. Rather, it is a distinct and well-defined model in its own right, whose capacity to recover the low-energy physics of Eq.~\eqref{EQ:hamiltonian_apbc} is so far a hypothesis to be tested. For now, we will leave the cutoff $\Lambda$ in Eq.~\eqref{eq:paraparticleLM} as a free parameter. Explicitly, the normal-ordered sum over flavors is given by 
\begin{equation}
:\sum_{\eta=1}^m \hat{\psi}^{+}_{p,s,\eta} \hat{\psi}^{-}_{{p,s,\eta}}: \ =  \left(\sum_{\eta=1}^m \hat{\psi}^{+}_{p,s,\eta} \hat{\psi}^{-}_{{p,s,\eta}}\right)- \Theta(-p),
\end{equation}
by flavor symmetry of the ground state, where $\Theta$ denotes the Heaviside step function. Such a paraparticle Luttinger Hamiltonian was written down previously in Ref.~\cite{villegas_bosonization}. However, we obtain a distinct partition function for $\hat{H}_{\mathrm{PL}}$ from Ref.~\cite{villegas_bosonization} and similarly pursue a distinct bosonization procedure from that work.


Finally, just as for fermions, Luttinger-model predictions for the low-energy behavior of paraparticle fields Eq.~\eqref{EQ:psi_fourier_modes} can be obtained by restricting their Fourier expansion to the vicinity of the Fermi points, yielding 
\begin{equation}
\hat{\psi}_{\eta}^+(x) : = e^{-ik_Fx} \hat{\psi}^+_{L,\eta}(x) + e^{ik_Fx}\psi^+_{R,\eta}(x),
\end{equation}
where left- and right- moving paraparticle fields are given by $\hat{\psi}^+_{s,\eta}(x) := \frac{1}{\sqrt{L}} \sum_{p} e^{ispx}\hat{\psi}^+_{p,s,\eta}$.


\subsection{Bosonic particle-hole spectrum\label{sec:bosonic_ph_states}}
We now derive the bosonic algebra of number-density fluctuations of Example 3 paraparticles. For concreteness, let us fix a single chiral branch $s$ that we suppress until Section~\ref{sec:operator_identities}, i.e. focus on the chiral paraparticle Luttinger Hamiltonian
\begin{equation}
\label{eq:CPL}
\hat{H}_{\mathrm{CPL}} = \sum_{p} v_F p :\sum_{\eta}\hat{\psi}^{+}_{p,\eta} \hat{\psi}^{-}_{p,\eta}: 
\end{equation}
with associated number operator
\begin{equation}
\hat{N} = \sum_{p}  :\sum_{\eta}\hat{\psi}^{+}_{p,\eta} \hat{\psi}^{-}_{p,\eta}:.
\end{equation}

The first step is to define the ``Dirac seas'' or particle-hole vacuum states of the bosonic theory. It will be simplest to set the momentum-space cutoff to be $\Lambda= 2\pi(\mathcal{N}-1/2)/L$ for some positive integer $\mathcal{N} >0$ that we will ultimately take to infinity, and write $p_n = 2\pi(n-1/2)/L$. For any momentum quantum number $n$ in the allowed range $-\mathcal{N}+1\leq n\leq \mathcal{N}$, states with $\hat{N} = n$ paraparticles relative to the ground state (and $\mathcal{N}+n$ paraparticles in total) can be labelled as
\begin{align}
\nonumber
&\ket{\{a_n , a_{n-1} , \ldots ,a_{-(\mathcal{N}-1)}\}} := \\
\label{EQ:n_filled_dirac_sea_states}
&\hat{\psi}^{+}_{p_n,a_n} \hat{\psi}^{+}_{p_{n-1},a_{n-1}} \ldots \hat{\psi}^{+}_{p_{-(\mathcal{N}-1)},a_{-(\mathcal{N}-1)}} \ket{0}.
\end{align}
We emphasize that $\ket{0}$ corresponds to the vacuum state of the theory, while states with $n=0$ correspond to the $m^{\mathcal{N}}$ degenerate ground states of $\hat{H}_{\mathrm{PL}}$.  More generally, sectors with $\hat{N}=n$ have degeneracy $m^{\mathcal{N}+n}$. Carefully accounting for this degeneracy, which does not arise for fermions, appears to be essential for constructively bosonizing Example 3 paraparticles.

To define the algebra of bosonic density fluctuations, it is simplest to let $\mathcal{N} \to\infty$ and define operators
\begin{align}
\label{EQ:bosonic_excitation_dagger}
    & \hat{b}^{\dagger}_q := \frac{i}{\sqrt{n_q}} \sum_{p} \sum_{\eta} \hat \psi^{+}_{p+q,\eta} \hat{\psi}^{-}_{p,\eta}, \\
\label{EQ:bosonic_excitation}    & \hat{b}_q := -\frac{i}{\sqrt{n_q}} \sum_{p} \sum_{\eta} \hat \psi^{+}_{p,\eta} \hat \psi^{-}_{p+q,\eta},
\end{align}
which respectively create and annihilate density waves with crystal momentum $q := 2 \pi n_q/L$ for integers $n_q >0$. These satisfy the key relations
 \begin{align}
    & 1. \ \ [\hat{b}_q , \hat{b}^{\dagger}_{q'}] = \delta_{q,q'}, \label{EQ:bosonic_CRs_1} \\
    & 2. \ \ [\hat{b}^{\dagger}_q , \hat{b}^{\dagger}_{q'}] = 0, \label{EQ:bosonic_CRs_2} \\
    & 3. \ \ [\hat{N},\hat{b}^{\dagger}_q] = 0 ,\label{EQ:bosonic_CRs_3} \\
    & 4. \ \ [\hat H_{\mathrm{CPL}},\hat{b}^{\dagger}_q] = v_F q ~ \hat{b}^{\dagger}_q, \label{EQ:bosonic_CRs_4} \\
    & 5. \ \ \hat{b}_{q} \ket{ \{ a_n , a_{n-1} ,\ldots \} } = 0, \label{EQ:bosonic_CRs_5}
    \end{align}
which were derived for $m=2$ flavors in Ref.~\cite{villegas_bosonization} and generalize straightforwardly to $m \geq 2$ flavors for Example 3 paraparticles. 

For all $n \in \mathbb{Z}$ and $s_q \in \mathbb{Z}_{\geq 0}$, denote multi-boson states on each particle-hole vacuum by
\begin{equation}
\label{EQ:bosonic_p_h_continuum_state}
    \ket{ \{ a_n ,\ldots \} , \{ s_q \} } := \left( \prod_{q>0} \frac{(\hat{b}^{\dagger}_q)^{s_q}}{\sqrt{s_q !}} \right) \ket{ \{ a_n ,\ldots \} }.
\end{equation}
These generate a Hilbert space of chiral bosons
\begin{equation}
\label{EQ:bosonic_hilbert_space}
\mathcal{H}_{\mathrm{CB}} := \mathrm{span}\left\{  \ket{ \{ a_n ,\ldots \} , \{ s_q \} } \right\},
\end{equation}
which is a subspace of the Fock space $\mathcal{H}_{\mathrm{CPL}}$ of the chiral paraparticle Luttinger Hamiltonian $\hat{H}_{\mathrm{CPL}}$ in the limit $\mathcal{N}\to\infty$.  

To compute the action of $\hat{H}_{\mathrm{CPL}}$ on the bosonic subspace $\mathcal{H}_{\mathrm{CB}}$, it remains to determine the eigenvalue of $\hat{H}_{\mathrm{CPL}}$ for each particle-hole vacuum, since its action within each sector is already determined by Eqs.~\eqref{EQ:bosonic_CRs_1}-\eqref{EQ:bosonic_CRs_5}. For our choice of anti-periodic boundary conditions, a direct calculation reveals that
\begin{equation}
\label{EQ:energy_of_lowest_N_state}
    \hat H_{\mathrm{CPL}} \ket{\{ a_n ,\ldots \}} = \left( \frac{\pi}{L} v_F n^2 \right) \ket{\{ a_n ,\ldots \}}
\end{equation}
for all allowed $n$, just as for fermions~\cite{constructive_bosonization}, which yields a chiral boson formulation of the chiral paraparticle Luttinger Hamiltonian, namely
\begin{equation}
\label{EQ:bosonic_repn_of_H}
\hat{H}_{\mathrm{CB}} := \sum_{q>0} v_F q ~ \hat{b}^{\dagger}_q \hat{b}_q + \frac{\pi}{L} v_F \hat N^2.
\end{equation}

\subsection{\label{sec:partition_function_calc} A generalization of Haldane's identity}
We have now assembled the ingredients required for establishing an equivalence between the bosonic partition function resulting from Eq.~\eqref{EQ:bosonic_repn_of_H} and the chiral paraparticle partition function resulting from Eq.~\eqref{eq:CPL}. This equivalence should be regarded as a necessary condition for bosonization to hold, rather than a sufficient condition, but nevertheless provides a non-trivial consistency check on our claim that the spectrum of particle-hole excitations $\mathcal{H}_{\mathrm{CB}}$ exhausts the full Hilbert space $\mathcal{H}_{\mathrm{CPL}}$ of the chiral paraparticle Luttinger model.


A subtlety of our approach is that we have to restore a finite regulator $\mathcal{N} < \infty$ in both these theories. On the paraparticle side, we impose this cutoff as a constraint on the allowed momentum quantum numbers $-\mathcal{N}+1 \leq n \leq \mathcal{N}$. On the bosonic side, we impose precisely this momentum-space constraint on the particle-hole vacua defined by Eq.~\eqref{EQ:n_filled_dirac_sea_states}. An important point is that if we were defining  $\hat{H}_{\mathrm{CB}}$ microscopically from $\hat{H}_{\mathrm{CPL}}$ with the cutoff in place, we would have to include this cutoff in the summation over $p$ that defines the bosonic operators Eqs.~\eqref{EQ:bosonic_excitation_dagger} and ~\eqref{EQ:bosonic_excitation}, thereby spoiling the bosonic commutation relations Eqs.~\eqref{EQ:bosonic_CRs_1}-\eqref{EQ:bosonic_CRs_5}. Here, we are instead treating $\hat{H}_{\mathrm{CB}}$ as a bosonic many-body Hamiltonian in its own right, with decoupled ``boson'' and ``vacuum'' sectors, and we are cutting off the vacuum sector alone. 

Intuitively, this regularization procedure amounts to discarding physics at arbitrarily high energies, in the sense that it recovers the continuum paraparticle and bosonic Hamiltonians in the continuum limit as $\mathcal{N}\to\infty$. It further ensures that for any finite value of the cutoff $\mathcal{N} < \infty$, the number of distinct particle-hole vacua on the paraparticle side of the proposed equivalence exactly matches the number of distinct vacua on the bosonic side. For these reasons, we expect our regularization scheme to yield physically valid conclusions in the continuum limit.

We first compute the canonical partition function of the chiral paraparticle Luttinger model with this regulator in place. As discussed in Section~\ref{subsec:introreview}, this factorizes as
\begin{equation}
Z_{\mathrm{CPL}} = \mathrm{tr}[e^{-\beta\hat{H}_{\mathrm{CPL}}}] = \prod_{n=-\mathcal{N}+1}^{\mathcal{N}}Z_{p_n},
\end{equation}
where $Z_{p_n}$ denotes the canonical partition function for the mode with momentum $p_n = 2\pi(n-1/2)/L$. Taking the normal ordering of $\hat{H}_{\mathrm{CPL}}$ into account, we find that
\begin{equation}
\label{eq:singlemodepf}
Z_{p_n} = \begin{cases} 1 + me^{-\beta v_F p_n}, & n> 0, \\ m+ e^{\beta v_F p_n}, & n \leq 0,
\end{cases}
\end{equation}
and consequently that 
\begin{equation}
Z_{\mathrm{CPL}} = m^{\mathcal{N}} \prod_{n=1}^{\mathcal{N}} (1+my^{2n-1})(1+y^{2n-1}/m),
\end{equation}
where it is convenient to write $y=e^{-\beta \pi v_F/L}$ and we have extracted a factor of $m^{\mathcal{N}}$ with a view to making contact with Jacobi's triple-product identity~\cite{hardy1979introduction} later on.

We next compute the partition function for the chiral boson Eq.~\eqref{EQ:bosonic_repn_of_H}, including the degeneracy factor $m^{\mathcal{N}+n}$ that counts the number of distinct paraparticle vacua with paraparticle number $\hat{N} = n$. This factorizes as
\begin{equation}
\label{eq:pffactorization}
Z_{\mathrm{CB}} = \mathrm{tr}[e^{-\beta\hat{H}_{\mathrm{CB}}}] =Z_{\mathrm{boson}}Z_{\mathrm{vacuum}},
\end{equation}
where the bosonic contribution is a product of geometric series for each $q$,
\begin{equation}
Z_{\mathrm{boson}}=  \prod_{q>0}\mathrm{tr}[e^{-\beta v_F q\hat{b}^\dagger_q\hat{b}_q}] = \prod_{n_q=1}^{\infty} \left(\frac{1}{1-y^{2n_q}}\right),
\end{equation}
while the vacuum contribution
\begin{equation}
Z_{\mathrm{vacuum}} =  \mathrm{tr}[e^{-\beta \pi v_F\hat{N}^2/L}] = \sum_{n=-(\mathcal{N}-1)}^{\mathcal{N}} m^{\mathcal{N}+n} y^{n^2},
\end{equation}
yielding
\begin{equation}
\label{eq:}
Z_{\mathrm{CB}} = m^{\mathcal{N}} \prod_{n_q=1}^{\infty} \left(\frac{1}{1-y^{2n_q}}\right) \sum_{n=-(\mathcal{N}-1)}^{\mathcal{N}} m^{n} y^{n^2}.
\end{equation}
The need for a finite regulator $\mathcal{N} < \infty$ in order to compare these partition functions is now clear: without it, both the paraparticle and bosonic partition functions would be infinite. 

The remarkable consequence of this analysis is that the \emph{ratio} between these partition functions
\begin{align}
\nonumber
\frac{Z_{\mathrm{CPL}}}{Z_{\mathrm{CB}}} &= \frac{\prod_{n_q=1}^{\infty} (1-y^{2n_q}) \prod_{n=1}^{\mathcal{N}} (1+my^{2n-1})(1+y^{2n-1}/m)}
{\sum_{n=-(\mathcal{N}-1)}^{\mathcal{N}}m^{n} y^{n^2}} \\
&\to 1
\end{align}
as $\mathcal{N} \to \infty$, where the limiting value of unity follows from the Jacobi triple-product identity and the fact that each product or sum appearing within this expression converges independently for any value of $m\geq2$, provided $y<1$~\cite{hardy1979introduction}.

An equivalent way to state this conclusion is that for all finite temperatures and system sizes, $k_BT,L < \infty$, the partition functions of the chiral paraparticle Luttinger model Eq.~\eqref{eq:CPL} and the chiral boson Eq.~\eqref{EQ:bosonic_repn_of_H} are asymptotically equal~\cite{bender1999advanced} as $\mathcal{N}\to \infty$, i.e.
\begin{equation}
\label{eq:asymptoticHaldane}
Z_{\mathrm{CPL}} \sim Z_{\mathrm{CB}}, \quad \mathcal{N} \to \infty.
\end{equation}
Thus bosonization for Example 3 paraparticles is a somewhat weaker statement than for fermions, for which this relation is a conventional equality~\cite{Haldane1981}. Nevertheless, Eq.~\eqref{eq:asymptoticHaldane} predicts that the ratio between these partition functions can be made arbitrarily close to unity for any $\beta>0$ and $m\geq 2$, which appears to be at variance with the conclusions of Ref.~\cite{villegas_bosonization} for $m=2$ flavors. 

Eq.~\eqref{eq:asymptoticHaldane} is one of the main results of this paper, and recovers the usual fermionic result~\cite{Haldane1981,constructive_bosonization} in the limit of a single flavor $m=1$. Eq.~\eqref{eq:asymptoticHaldane} provides strong evidence that the description of chiral Example 3 paraparticles in terms of degenerate chiral bosons is complete for any number of flavors $m \geq 2$.


\subsection{Operator identities and a Green's function \label{sec:operator_identities}}

We now return to the two-band Luttinger model $\hat{H}_{\mathrm{PL}}$ of primary interest, Eq.~\eqref{eq:paraparticleLM}. Our goal is a fully microscopic construction of the paraparticle operators in terms of bosonic ones. We proceed by first enumerating the particle-hole vacua of the two-band system, before using these to construct ``Klein factors''~\cite{Haldane1981,kotliar1996toulouse,constructive_bosonization,sénéchal1999introductionbosonization} explicitly for left- and right-moving paraparticles, which turns out to be more involved than in the fermionic case. This provides the framework needed to express the paraparticle operators in terms of bosonic ones. Finally, we validate the resulting expressions by using them to compute Green's functions for chiral paraparticles and verifying these against a fully microscopic calculation.

\subsubsection{Two-band Dirac seas and their bosonic excitations}
It is first useful to define two-band Dirac sea states that generalize Eq.~\eqref{EQ:n_filled_dirac_sea_states}. As above, we maintain a cutoff $\mathcal{N}<\infty$. Then a direct generalization of Eq.~\eqref{EQ:n_filled_dirac_sea_states} reads
\begin{align}
    \nonumber
    & \ket{ \{ a_{L,n_L},\ldots,a_{L,-(\mathcal{N}-1))}\},\{ a_{R,n_R},\ldots,a_{R,-(\mathcal{N}-1))}\}}  \\
    & :=  \nonumber \left( \hat{\psi}^{+}_{p_{n_L},L,a_{L,n_L}}\ldots \hat{\psi}^{+}_{p_{-(\mathcal{N}-1)},L,a_{L,-(\mathcal{N}-1)}}\right) \\ 
    \label{EQ:full_EFT_GS}
    & \left( \hat{\psi}^{+}_{p_{n_R},R,a_{R,n_R}}\ldots \hat{\psi}^{+}_{p_{-(\mathcal{N}-1)},R,a_{R,-(\mathcal{N}-1)}}\right)     \ket{0},
\end{align}
where we now distinguish the flavors corresponding to left- and right-movers respectively, and these states contain $2\mathcal{N}+n_L+n_R$ paraparticles relative to the vacuum state. 

Defining left- and right-moving bosonic operators $\hat{b}_{q,L/R}$ for each chiral branch as in Eqs.~\eqref{EQ:bosonic_excitation_dagger} and ~\eqref{EQ:bosonic_excitation} in the continuum limit $\mathcal{N}\to\infty$ and noting that
\begin{equation}
[\hat{b}_{q,s},\hat{b}^\dagger_{q',s'}]=[\hat{b}^\dagger_{q,s},\hat{b}^\dagger_{q',s'}] = 0, \quad s\neq s',
\end{equation}
motivates the bosonic effective Hamiltonian 
\begin{equation}
\label{EQ:effective_bosonic_theory}
    \hat H_{\mathrm{B}} = \sum_{q>0,\,s=L,R} v_{F} q \hat{b}^{\dagger}_{q,s} \hat{b}_{q,s} \ + \frac{\pi v_F}{L} \sum_{s=L,R} \hat N^2_s
\end{equation}
for particle-hole excitations about each particle-hole vacuum, which is precisely the low-energy effective theory of free spinless fermions \cite{Giamarchi2004QuantumPI}. From these many-body bosonic operators, we can in turn define left- and right-moving bosonic field operators~\cite{constructive_bosonization}
\begin{equation}
    \label{EQ:phi_R/L_defn}
    \hat{\varphi}^{\dagger}_{s}(x) := -\sum_{q>0} \frac{1}{\sqrt{n_q}} e^{isqx}e^{-aq/2} \hat{b}^{\dagger}_{q,s},\quad s=L,R,
\end{equation}
and corresponding real fields
\begin{equation}
    \label{EQ:Phi_defn}
    \hat{\phi}_{s}(x) := \hat{\varphi}_{s}(x) + \hat{\varphi}^{\dagger}_{s}(x),\quad s=L,R,
\end{equation}
where $a = \mathcal{O}(\Lambda^{-1})$ is an optional cutoff scale that we will use later to regulate certain correlation functions and within these expressions, right-movers correspond to the sign $s=+1$.

We emphasize that this low-energy theory does not differ from fermions at the level of its bosonic fields, which is consistent with the conclusions reached in previous work~\cite{villegas_bosonization,schuricht_sirker}. Where it does differ is in the details of how paraparticle operators are expressed in terms of bosonic operators, specifically the resulting algebra of Klein factors, which was not addressed in previous treatments.


\subsubsection{Klein factors}

When bosonizing multiple flavors of fermions, reconstructing fermion field operators from bosonic ones requires the introduction of additional ``Klein factors'', which can add or remove fermions and enforce the fermionic anticommutation relations~\cite{Haldane1981,kotliar1996toulouse,constructive_bosonization,sénéchal1999introductionbosonization}. For instance, bosonizing the Hamiltonian Eq.~\eqref{EQ:hamiltonian_apbc} for $m$ fermion flavors, rather than $m$ paraparticle flavors, would require $2m$ Klein factors in total -- one operator for each flavor and for each Fermi point -- which all mutually anticommute. For paraparticles, the corresponding algebra of Klein factors must instead be constructed to respect Eqs.~\eqref{EQ:linearized_bands_CRs_mp} and~\eqref{EQ:linearized_bands_CRs_pp}. Crucially, the left/right label can no longer be viewed merely as an additional flavor index as in the fermionic case, owing to the non-trivial exchange statistics of Example 3 paraparticles. In this section we construct the Klein factors and hence the paraparticle field operators of the low-energy effective theory explicitly.

We define the Klein factors to be the many-body operators $\hat{F}^{\dagger}_{s,\eta}$ that commute with both left- and right-moving chiral bosons and act on the particle-hole vacua in Eq.~\eqref{EQ:full_EFT_GS} by occupying the lowest-energy unoccupied level with indices $(s,\eta)$. For finite $\mathcal{N}$, the Klein factor $\hat{F}^{\dagger}_{s,\eta}$ acts on the state Eq.~\eqref{EQ:full_EFT_GS} in precisely the same way as $\hat{\psi}^{+}_{ p_{n_{s}+1},s,\eta}$, up to an overall phase of $(-1)^{\mathcal{N}+n_L}$ for right-movers, $s=R$, that reflects the anticommutation relation Eq.~\eqref{EQ:linearized_bands_CRs_pp}, i.e.
\begin{align}
    &\hat{F}^{\dagger}_{L,\eta} \ket{\{a_{L,n_L},\ldots\}\{a_{R,n_R},\ldots\}}  
    \nonumber \\
    &:= \ket{\{\eta,a_{L,n_L},\ldots\}\{a_{R,n_R},\ldots\}},
    \label{EQ:klein_L_action}\\
    &\hat{F}^{\dagger}_{R,\eta} \ket{\{a_{L,n_L},\ldots\}\{a_{R,n_R},\ldots\}} \nonumber \\
    &:= (-1)^{\mathcal{N}+n_L} \ket{\{\eta,a_{L,n_L},\ldots\}\{a_{L,-(\mathcal{N}-1)},a_{R,n_R},\ldots\}}.
    \label{EQ:klein_R_action}
\end{align}
These microscopic definitions imply the following commutation relations in the limit $\mathcal{N} \to \infty$:
\begin{align}
\label{EQ:klein_comutes_with_bosons}
    & [\hat{F}^{\dagger}_{s,\eta} , \hat{b}^{\dagger}_{q,s'} ] = [\hat{F}^{\dagger}_{s,\eta} , \hat{b}_{q,s'} ] = 0, 
 \\
\label{EQ:RL_antiswap}
    & \hat{F}^{\dagger}_{L,\eta}  \hat{F}^{\dagger}_{R,\eta'} = -\hat{F}^{\dagger}_{R,\eta}  \hat{F}^{\dagger}_{L,\eta'}, \\
     & \hat{F}_{L,\eta} \hat{F}^{\dagger}_{R,\eta'}=\hat{F}_{R,\eta} \hat{F}^{\dagger}_{L,\eta'}= 0, \quad \eta \neq \eta', \\
     & \sum_{\eta} \hat{F}_{L,\eta} \hat{F}^{\dagger}_{R,\eta}=-\sum_{\eta}\hat{F}_{R,\eta}^\dagger \hat{F}_{L,\eta}, \\
     \label{EQ:FF_dag}
    & \hat{F}_{s,\eta} \hat{F}^{\dagger}_{s,\eta'} = \delta_{\eta,\eta'},  \\
    \label{EQ:F_dagF}
    & \sum_{\eta} \hat{F}^{\dagger}_{s,\eta} \hat{F}_{s,\eta} = \hat{\mathbbm{1}}, \\
     & [\hat{N}_{s} , \hat{F}^{\dagger}_{\eta,s'} ] = \delta_{s,s'} \hat{F}^{\dagger}_{s,\eta}.\label{EQ:F_dagN} 
\end{align}

As for fermions, Eq.~\eqref{EQ:F_dagN} implies that the paraparticle Klein factors evolve in imaginary time $\tau=it$ under the Hamiltonian Eq.~\eqref{EQ:effective_bosonic_theory}, as 
\begin{equation}
    \label{EQ:F_eta_time_evolution}
        e^{\tau \hat H_{\mathrm{B}}} \hat{F}_{s,\eta} e^{-\tau \hat H_{\mathrm{B}}} =  \hat{F}_{s,\eta}e^{-\frac{2 \pi v_F}{L} \left(\hat{N}_{s}-\frac{1}{2}\right)\tau}
\end{equation}

\subsubsection{Bosonization identity and paraparticle Green's functions}
We are now in a position to write down microscopic expressions for the paraparticle field operators in terms of bosonic ones. Following the procedure of constructive bosonization (see Appendix \ref{app:constructive_bosonization} for details), we obtain the bosonization identity
\begin{align}
\label{EQ:psi^-(x)_operator_identity}
\hat{\psi}_{s,\eta}^-(x)=\frac{1}{\sqrt{2\pi a}}\hat{F}_{s,\eta} e^{-is\left(\frac{2\pi}{L}\right)\left(\hat{N}_s-\frac{1}{2}\right)x} e^{-i\hat{\phi}_s(x)}
\end{align}
for left- and right-movers $s=L/R$.

To test the consistency of this bosonized description of linearly dispersing paraparticles, we focus on right-movers alone and perform the customary~\cite{constructive_bosonization,sénéchal1999introductionbosonization} check of computing imaginary-time Green's functions
\begin{align}
    \label{EQ:green_function_finite_T}
    & \langle \hat \psi_{R,\eta}^{-}(x,\tau) \hat \psi_{R,\eta'}^{+}(0,0) \rangle_{\beta} \nonumber \\
    & := \frac{1}{Z} \mathrm{Tr} [ e^{- \beta \hat H_{\mathrm{CPL}} } \hat{\psi}_{R,\eta}^{-}(x,\tau) \hat{\psi}_{R,\eta'}^{+}(0,0) ]
\end{align}
in the limit of an infinite system, where we assume a non-zero temperature $\beta < \infty$ and set $x,\tau>0$ for simplicity. As in Eq.~\eqref{eq:pffactorization}, it will be useful to write $Z = Z_{\mathrm{boson}} Z_{\mathrm{vacuum}}$. We first apply the bosonization identity to yield (suppressing the subscript $R$ for fields)
\begin{align}
\nonumber
&\hat{\psi}_{\eta}^{-}(x,\tau) \hat{\psi}_{\eta'}^{+}(0,0)\\
\nonumber
&= \frac{1}{2\pi a} \hat{F}_{R,\eta} e^{-\left(\frac{2\pi}{L}\right)\left(\hat{N}_{R}-\frac{1}{2}\right)(ix+v_F\tau)} e^{-i\hat{\phi}(x,\tau)}e^{i\hat{\phi}(0,0)} \hat{F}_{R,\eta'}^\dagger \\
&= \frac{\delta_{\eta\eta'}}{2\pi a} e^{-\left(\frac{2\pi}{L}\right)\left(\hat{N}_{R}+\frac{1}{2}\right)(ix+v_F\tau)} e^{-i\hat{\phi}(x,\tau)}e^{i\hat{\phi}(0,0)},
\end{align}
where we successively applied Eqs.~\eqref{EQ:F_dagN} and \eqref{EQ:FF_dag} to eliminate the Klein factors. It is clear from this expression that the thermal expectation value factorizes into ``vacuum'' and ``boson'' contributions. Computing each of these separately and maintaining the vacuum cutoff $\mathcal{N}$ to begin with, we find that
\begin{align}
\nonumber
&\langle e^{-\left(\frac{2\pi}{L}\right)\left(\hat{N}_{R}+\frac{1}{2}\right)(ix+v_F\tau)} \rangle_{\beta} \\
&\to \frac{ \sum_{n\in\mathbb{Z}} m^n e^{-\frac{\beta \pi v_F n^2}{L}}e^{-\left(\frac{2\pi}{L}\right)(n+\frac{1}{2})(ix+v_F\tau)}}{\sum_{n\in\mathbb{Z}}m^n e^{-\frac{\beta \pi v_F n^2}{L}}}
\end{align}
as $\mathcal{N} \to\infty$. Meanwhile the bosonic contribution is standard and given by~\cite{constructive_bosonization}
\begin{equation}
\langle  e^{-i\hat{\phi}(x,\tau)}e^{i\hat{\phi}(0,0)} \rangle_{\beta} \sim \frac{\pi a}{\beta v_F\sin{\left(\frac{\pi}{\beta v_F}(ix+v_F\tau)\right)}}
\end{equation}
as $L \to \infty$ and $a \to 0^+$. We therefore focus our attention on the vacuum contribution, for which it is useful to define what is essentially a grand partition function
\begin{equation}
\mathcal{Z}_{\mathrm{vacuum}}(w) := \sum_{n \in \mathbb{Z}} m^n e^{- \frac{\beta\pi v_Fn^2}{L}} e^{- \left(\frac{2 \pi}{L}\right)(n+1/2)w},
\end{equation}
so that $Z_{\mathrm{vacuum}} = \mathcal{Z}_{\mathrm{vacuum}}(0)$. Now it follows by the Euler-Maclaurin formula~\cite{bender1999advanced} that to leading asymptotic order in $L/(\beta\pi v_F)$, this sum may be approximated as an integral,
\begin{align}
\nonumber
\mathcal{Z}_{\mathrm{vacuum}}(w) \sim \int_{-\infty}^{\infty} dn \ e^{-\left(\frac{\beta \pi v_F}{L}\right)\left(n^2-\frac{L}{\beta\pi v_F}(\log{m}-(2\pi/L)w) n \right)} \\
\sim \sqrt{\frac{L}{\beta v_F}}\mathrm{exp}{\left(\frac{L}{4 \pi \beta v_F} \log^2{(m)}-\frac{\log{(m)}}{\beta v_F}w\right)},
\end{align}
where at each stage we keep only the leading asymptotic contributions as $L \to \infty$. It follows from this expression that
\begin{align}
\nonumber
&\langle e^{-\left(\frac{2\pi}{L}\right)\left(\hat{N}_{R}+\frac{1}{2}\right)(ix+v_F\tau)} \rangle_{\beta} = \frac{\mathcal{Z}_{\mathrm{vacuum}}(ix+ v_F \tau)}{\mathcal{Z}_{\mathrm{vacuum}}(0)}\\
&\sim e^{-\frac{\log{(m)}}{\beta v_F}(ix+ v_F \tau)}
\end{align}
as $L \to \infty$ and therefore that
\begin{align}
\label{EQ:final_green_function_ex.3_bosonization}
\nonumber
&\langle \hat \psi_{\eta}^{-}(x,\tau) \hat \psi_{\eta'}^{+}(0,0) \rangle \\
&\sim \delta_{\eta,\eta'} \frac{e^{-\frac{\log(m)}{\beta v_F} \left( ix + v_F \tau \right) }}{2\beta v_F \sin{\left( \frac{\pi}{\beta v_F}(ix+v_F \tau + a)\right)}},
\end{align}
which perfectly recovers the result of a microscopic calculation in terms of paraparticles as $a \to 0^+$, see Appendix~\ref{app:green_function_calcs}.

\section{Correlation functions of Maassarani-Mathieu spin chains}
\label{sec:exactspin}
Our results in the previous section indicate that the low-energy physics of partially filled bands of Example 3 paraparticles in one spatial dimension is largely analogous to the Luttinger-liquid phase of 1D metals. In particular, the bosonized low-energy effective field theory in both cases is a free bosonic field theory, with paraparticles exhibiting small deviations from conventional Luttinger-liquid physics (e.g. the $m$-dependent term in Eq.~\eqref{EQ:final_green_function_ex.3_bosonization} for $m\geq 2$ and non-zero temperature).

While we expect this analogy with 1D metals to provide a faithful account of the low-energy physics of the tight-binding paraparticle chain Eq.~\eqref{EQ:paraparticle_spin_chain}, it is less clear that it is applicable to the underlying Maassarani-Mathieu spin chain Eq.~\eqref{EQ:spin_chain}. This is because the local spin operators that define the MM chains are many-body and spatially nonlocal in the paraparticle language, by Eq.~\eqref{EQ:spins_in_terms_of_paraparticles}. For this reason, we might expect spin correlation functions that are few-body in the spin language but many-body in the paraparticle language to exhibit distinct behavior from spin correlation functions that are few-body on both sides of the generalized Jordan-Wigner transformation. A well-known example of such a distinction arises for transverse versus longitudinal ground-state spin correlation functions of the spin-$1/2$ XX chain: the long-distance asymptotics for these two cases is distinct, with transverse correlation functions decaying with distance $r$ as $r^{-1/2}$, while longitudinal correlation functions decay instead as $r^{-2}$~\cite{takahashi1999thermodynamics}. Both power laws reflect the Luttinger parameter that specifies the underlying Luttinger-liquid phase of matter and can be obtained from bosonization~\cite{Giamarchi2004QuantumPI}.

Here, we show that the MM chains exhibit a much starker distinction between ``longitudinal'' and ``transverse'' correlation functions. In particular, we find that ``longitudinal'' ground-state correlation functions $\langle \hat{n}_0 \hat{n}_r \rangle_{\beta = \infty}$ exhibit standard Luttinger liquid decay, scaling as $r^{-2}$, while ``transverse'' correlation functions $\langle \hat{y}^+_{0,a} \hat{y}^-_{r,b}\rangle_{\beta=\infty}$ decay \emph{exponentially} in $r$ as $r\to \infty$. Our terminology reflects the fact that these definitions recover the standard longitudinal and transverse correlation functions of the XX model in the limit $m=1$. We interpret the exponential decay of transverse correlation functions for $m \geq 2$ as a signature of an emergent, ``flavor-incoherent Luttinger-liquid'' phase of matter in the Maassarani-Mathieu spin chains, whose defining characteristics we summarize at the end of this section.

\subsection{Longitudinal spin-spin correlation functions}

We first compute an exact longitudinal correlation function of the flavor-symmetric densities $\hat{n}(x) = \sum_{a} \hat y^+_{x,a} \hat y^-_{x,a} = \sum_{a} \hat \psi^+_{x,a} \hat \psi^-_{x,a}$, i.e.
\begin{equation}
    \label{EQ:flavor_sym_density}
    \langle \hat{n}(x,t)\hat{n}(y,0) \rangle_{\beta} = \langle \sum_{a,b} e^{i \hat H t} \hat \psi^+_{x,a} \hat \psi^-_{x,a} e^{-i \hat H t} \hat \psi^+_{y,b} \hat \psi^-_{y,b} \rangle_{\beta}~.
\end{equation}
This is straightforwardly computed by transforming to Fourier modes. Defining ${n_{k} := \sum_{a} \langle \hat{\psi}^+_{ka} \hat{\psi}^-_{k,a} \rangle_{\beta} = m/(m+e^{\beta ( \varepsilon (k) - \mu )})}$, direct evaluation of the four-point function for Example 3 paraparticles in Fourier space yields
$\sum_{a,b} \langle \hat{\psi}^+_{q',a} \hat{\psi}^-_{k',a}\hat{\psi}^+_{k,b}\hat{\psi}^-_{q,b}\rangle_{\beta} = 
n_{k'}n_{q}\left(\delta_{qk}\delta_{q'k'}-\delta_{qq'}\delta_{kk'}\right) + \delta_{qq'} \delta_{kk'} n_q$. For an open chain, the connected part of this correlation function is
\begin{align}
\label{EQ:fourier_modes_four_point_SF}
& C_{nn}(x,y;t,\beta)  := \langle \hat{n}(x,t) \hat{n}(y,0) \rangle_{\beta} - \langle \hat{n}\rangle_{\beta}^2 = \left( \frac{2}{N+1} \right)^{2} \nonumber \\
& \sum_{k,q} e^{i (\varepsilon(q) - \varepsilon(k))t} \sin(qx) \sin(qy) \sin(kx) \sin(ky) ~ n_q (1 - n_k).
\end{align}
Upon taking the thermodynamic limit followed by the bulk limit, i.e. first letting $N \to \infty$, then letting $x,y \to \infty$ with $r := x-y$ fixed, Eq.~\eqref{EQ:fourier_modes_four_point_SF} simplifies to
\begin{align}
\label{EQ:fourier_modes_four_point_SF_BULK}
    C_{nn}(r,t) =
    \int_{-\pi}^{\pi} \int_{-\pi}^{\pi} \frac{dq ~ dk}{(2 \pi)^2} e^{i(q-k)r} e^{i (\varepsilon(q) - \varepsilon(k)) t} n_q (1 - n_k).
\end{align}
 When $\beta \to \infty$, $n_p \to \Theta(k_F - p)$ and hence Eq.~\eqref{EQ:fourier_modes_four_point_SF_BULK} predicts that the dynamical response of this longitudinal correlation function at zero temperature is precisely that of free spinless fermions. In this limit, one recovers the usual one-dimensional, static, Friedel-type response ${C_{nn}(r,0) = -(1-\cos{(2k_Fr)})/(2\pi^2 r^2)}$ as claimed.

\subsection{Transverse spin-spin correlation functions}
We now compute exact, transverse, and static zero-temperature correlation functions of the MM chains by using the generalized Jordan-Wigner transformation Eq.~\eqref{EQ:paraparticle_JWT_Wang} to express them in terms of paraparticles. Specifically, consider the open spin chain Eq.~\eqref{EQ:spin_chain} on $N$ sites. We seek to compute ${C_{ab}(j+x;j) :=  \langle \hat y^+_{j+x,a} \hat y^-_{j,b} \rangle_{\beta=\infty}}$. Applying the inverse Jordan-Wigner transformation in Eq.~\eqref{EQ:spins_in_terms_of_paraparticles} to this correlation function yields (after some non-trivial simplifications, see Appendix \ref{app:bulk_limit_is_safe})
  \begin{align}
\label{EQ:important_JW_string_property}
      C_{ab}(j+x ; j) =  \langle  \mathcal{M}_{j+1}[ \ldots \mathcal{M}_{j+x-1}[ \hat \psi^{+}_{j+x,a} ] \ldots ] \hat \psi^{-}_{j,b}\rangle_{\beta=\infty}.
  \end{align}
Eq.~\eqref{EQ:important_JW_string_property} ensures that the complexity of calculating $C_{ab}(j+x;j)$ depends only on $x$. In particular, this enables us to probe bulk correlation functions by first letting $N \to \infty$ and then letting $j \to \infty$. 

\begin{figure*}[t]
  \centering
\includegraphics[width=0.99\linewidth]{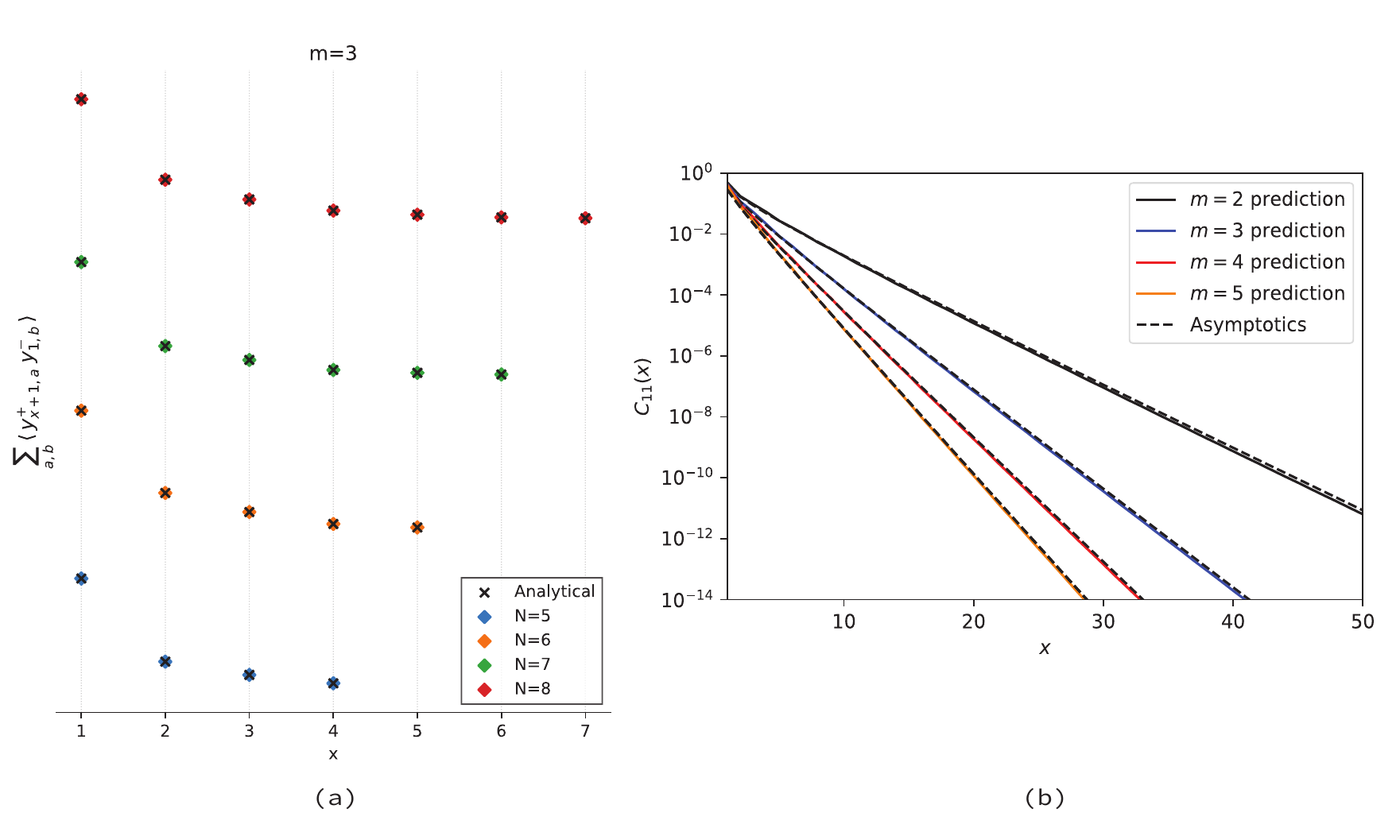}
    
  \caption{In all plots, $J=1$. \textbf{(a)} Check of analytical formula for flavor-summed transverse static correlations in Eq.~\eqref{EQ:y^p_y^m_cf} against exact diagonalization for the $N=5,6,7,8$ site open MM chain, with $m=3$ flavors and chemical potential $\mu=0.3$. We consider edge correlations across the length of the chain, i.e. $j=1$ and $1 \leq x \leq N-1$ in Eq.~\eqref{EQ:y^p_y^m_cf}. \textbf{(b)} Comparison of the Toeplitz determinant formula Eq.~\eqref{EQ:y^p_y^m_cf} for flavour-diagonal correlations $a=b=1$ (solid) with the large-$x$ asymptotics predicted by Ehrhardt's Fisher-Hartwig theorem for different values of $m$ in Eq.~\eqref{EQ:large_x_toepltiz_asymptotics} (dashed), at fixed chemical potential $\mu=1$ for fixed left endpoint $j=1$. Here a chain of length $N=200$ sites is more than sufficient for convergence and we obtain excellent agreement with the asymptotic prediction.}
  \label{fig:dets}
\end{figure*}

Unlike for Jordan-Wigner fermions, Eq.~\eqref{EQ:important_JW_string_property} does not admit a direct simplification using Wick's theorem or its paraparticle generalizations~\cite{wang2026rparastatisticsifoundation}, because of the exponential proliferation of terms arising from the recurrence relation Eq.~\eqref{EQ:spins_in_terms_of_paraparticles} when $m \geq 2$. Nevertheless, using constructive bosonization as a guide, it is possible to resum these terms to extract a spinless-fermion-like contribution, which \emph{can} be treated using Wick's theorem, see Appendix~\ref{app:exact_spin_corrlns} for details. This ultimately results in an exact expression for $C_{ab}(j+x;j)$, as follows. Defining 
\begin{equation}
  \label{EQ:g_definition}
  g_m(x,y) := - \delta_{x,y} + \frac{m+1}{m} \sum _{k< k_F} \left( \frac{2}{N+1} \right) \sin(k x) \sin(k y),
\end{equation}
we find that
\begin{align}
\label{EQ:y^p_y^m_cf}
& C_{ab}(j+x;j) := \langle \hat y^+_{j+x,a} \hat y^-_{j,b} \rangle = \frac{\delta_{a b}}{m+1} \times \\
& \det
\begin{bmatrix}
g_m(j,j+1) & \cdots & g_m(j,j+x) \\
g_m(j+1,j+1) & \cdots & g_m(j+1,j+x) \\
\vdots & \ddots & \vdots \\
g_m(j+x-1,j+1) & \cdots & g_m(j+x-1,j+x) \nonumber
\end{bmatrix} 
\end{align}
where $1 \leq j \leq N-1$ and $1 \leq x \leq N-j$~. This generalizes the standard Toeplitz determinant structure of transverse correlation functions of the spin-$1/2$ XX chain~\cite{takahashi1999thermodynamics} to Maassarani-Mathieu chains for all $m \geq 2$. For $m=2$, it recovers the zero-temperature, equal-time limit of the results derived from Bethe-ansatz techniques in Ref.~\cite{abarenkova2001correlators}, which did not however address the asymptotic behavior of interest here. For small values of $N$ and $m$, we have validated this expression against exact diagonalization, see left panel of Fig.~\ref{fig:dets} for an example with $m=3$.

Taking the bulk limit described above, we define $C_{ab}(x) := {\lim_{j \to \infty} \lim_{N \to \infty} C_{ab}(j+x;j)}$. The inner, thermodynamic limit $N \to \infty$ yields
\begin{align}
\label{EQ:g_m_in_thermo_limit}
    & g_m(j+r',j+r) \to - \delta_{r',r} + \\
    & \left( \frac{m+1}{m} \right)  \int_{0}^{k_F} \frac{dk}{\pi} \left( \cos(k(r'-r)) - \cos(k(2j + r' + r)) \right) \nonumber
\end{align}
in Eq.~\eqref{EQ:g_definition}.  The outer, bulk limit $j \to \infty$ then suppresses the second, rapidly oscillating contribution to the integrand in Eq.~\eqref{EQ:g_m_in_thermo_limit}. In order to obtain bulk transverse correlation functions $C_{ab}(x)$ for the MM chains, it therefore suffices to replace every matrix element $g_m(j+r',j+r)$ in Eq.~\eqref{EQ:y^p_y^m_cf} by 
${g_m(r'-r) := \int_{-\pi}^{\pi} \frac{dk}{2\pi}\,f_m(k) e^{-i k (r'-r+1)}}$, where $f_m(k) := e^{ik}\left(-1+\left( \frac{m+1}{m}\right) \theta(k_F - |k|)\right)$. This simplification casts Eq.~\eqref{EQ:y^p_y^m_cf} in the standard form of a Toeplitz determinant with ``generating function" $f_m(k)$ that exhibits two discontinuities $\pm k_F$ in $(-\pi,\pi)$. In particular, the function $f_m(k)$ falls under the scope of the generalized Fisher-Hartwig theorem proved by Ehrhardt~\cite{ehrhardt2001status}, with dominant asymptotic behavior following from the Fisher-Hartwig decomposition
\begin{equation}
\label{eq:FH}
f_m(k) = e^{-\frac{k_F\log{m}}{\pi}}(e^{-i(\pi-(k+k_F))})^{b_-}(e^{-i(\pi-(k-k_F))})^{b_+},
\end{equation}
where $b_\pm =\frac{1}{2}\pm \frac{i}{2\pi}\log{m}$ and the respective branch cuts are along $k=\pm k_F$ (see e.g. Refs.~\cite{basor1991fisher,OVCHINNIKOV2007357}). Ehrhardt's theorem then implies that
\begin{align}
\label{EQ:large_x_toepltiz_asymptotics}
C_{ab}(x) \sim A\delta_{ab} \frac{e^{- \frac{k_F\log{m}}{\pi} x}}{x^{\frac{1}{2} \left( 1 - \left( \frac{\log{m}}{\pi} \right)^2 \right)}}, \quad x \to \infty, 
\end{align}
where the power-law exponent is determined from the Fisher-Hartwig decomposition Eq.~\eqref{eq:FH} by $b_+^2 + b_-^2 = 1/2-(\log{m}/\pi)^2/2$ and the constant prefactor
\begin{align}
\nonumber
A = &\frac{|2\sin{k_F}|^{\frac{1}{2}\left(1+\left(\frac{\log(m)}{\pi}\right)^2\right)}}{m+1}\\
&\left|\Gamma\left(\frac{1}{2}+i\frac{\log{m}}{2\pi}\right)G\left(\frac{1}{2}+i\frac{\log{m}}{2\pi}\right)^2\right|^2,
\end{align}
where $G$ denotes the Barnes G-function that is entire and satisfies $G(z+1)=\Gamma(z)G(z)$~\cite{Whittaker_Watson_1996}. The right panel of Fig.~\ref{fig:dets} compares this asymptotic bulk prediction to the exact finite-size result Eq.~\eqref{EQ:y^p_y^m_cf} for large $N$; the agreement is excellent as expected. As an additional consistency check, Eq.~\eqref{EQ:large_x_toepltiz_asymptotics} reproduces the standard XX-chain asymptotics~\cite{OVCHINNIKOV2007357,Ivanov_2013} when $m=1$.

\subsection{Interpretation as a flavor-incoherent Luttinger-liquid phase of matter}
\label{sec:flavinc}
Our results above imply that the MM chains exhibit a striking qualitative distinction between their longitudinal and transverse correlation functions. On the one hand, their longitudinal correlation functions are free-fermion-like and exhibit standard, Luttinger-liquid-type power-law decay as $r^{-2}$, which is consistent with the apparent conformal invariance of the bosonized low-energy effective field theory of the equivalent paraparticle chain, Eq.~\eqref{EQ:effective_bosonic_theory}. On the other hand, the transverse correlation functions of the MM chains decay exponentially by Eq.~\eqref{EQ:large_x_toepltiz_asymptotics}, with an unusual dependence of the correlation length on the logarithm of the number of flavors.

This unusual phenomenology turns out to be precisely that of a ``spin-incoherent Luttinger-liquid'' phase of matter~\cite{Fiete2007}. Indeed, the finite correlation length $\xi = \frac{\pi}{k_F\log{m}}$ implied by Eq.~\eqref{EQ:large_x_toepltiz_asymptotics} recovers the 1991 result of Berkovich for the infinitely repulsive Yang-Gaudin model~\cite{berkovich1991temperature} in the special case $m=2$, see also Ref.~\cite{cheianov2004nonunitary}. Moreover, the distinction we observe between longitudinal and transverse correlation functions of the Maassarani-Mathieu chains mirrors the distinction between correlation functions of number-conserving versus number-non-conserving operators for spin-incoherent Luttinger liquids~\cite{Fiete2007}. However, the subleading power-law exponent in Eq.~\eqref{EQ:large_x_toepltiz_asymptotics} is not quite the usual exponent $\nu_{\mathrm{F}} = 1-(\log{m}/\pi)^2/2$ for strongly interacting fermions~\cite{berkovich1987correlation,berkovich1991temperature,cheianov2004nonunitary}; rather, it is the exponent $\nu_{\mathrm{B}} = 1/2-(\log{m}/\pi)^2/2$ that characterizes the \emph{bosonic} variant of the spin-incoherent Luttinger liquid~\cite{Cheianov_2005,P_u_2019}.

Thus the low-energy physics of the spin-$S$ MM chains is that of a bosonic, spin-incoherent Luttinger-liquid phase of matter with effective spin $S' = (S-1)/2$. This discrepancy in spin quantum numbers reflects the fact that for the MM chains, it is the number of emergent paraparticle flavors $m=2S$ of the chain that determines the asymptotic behavior of correlation functions, rather than the Hilbert-space dimension $d=2S+1$ of the onsite pseudospin degrees of freedom. The bosonic behavior of the correlation functions is similarly consistent with the bosonic exchange statistics of the microscopic spin operators $\hat{y}^+_{j,a}$ that define the MM chain. In order to reflect these microscopic differences, particularly the distinction between exact flavor degeneracy as opposed to approximate spin degeneracy, we refer to the low-energy state of the MM chains as a ``flavor-incoherent Luttinger liquid''. 

We expect that this state extends to a flavor-incoherent Luttinger-liquid \emph{phase} of matter that is stable to suitable (marginal or irrelevant) charge-sector perturbations of the MM chains, in the same way that the conventional Luttinger-liquid phase of matter is stable to a wide variety of such perturbations~\cite{Giamarchi2004QuantumPI}. For example, stability in the charge sector follows immediately from the bosonic effective theory Eq.~\eqref{EQ:effective_bosonic_theory}~\cite{Giamarchi2004QuantumPI} (see also Refs.~\cite{villegas_bosonization,schuricht_sirker}). Stability of the transverse correlation functions Eq.~\eqref{EQ:large_x_toepltiz_asymptotics} is similarly indicated by the reduction of these correlation functions to a spinless-fermion-like object in Eq.~\eqref{EQ:prefactor_sum_y+y-}, which is reminiscent of the path-integral approach to spin-incoherent Luttinger liquids~\cite{fiete_balents_incoherent_luttinger_prl}, and suggests that these transverse correlation functions will merely be renormalized by perturbations that preserve the Luttinger-liquid phase in the charge sector. At the same time, assessing the stability of this conjectured phase of matter to flavor-symmetry-breaking perturbations beyond the charge sector seems to require further technical innovations, as we discuss further in the conclusion.


\section{Hydrodynamics of non-interacting paraparticles}
\label{sec:hydro}
In this Section, we provide a general treatment of the hydrodynamics of non-interacting paraparticles before discussing its implications for the hydrodynamics of Maassarani-Mathieu chains.
\subsection{Tight-binding paraparticle chain}
For concreteness, consider an infinite tight-binding chain of paraparticles with $m$ flavors,
\begin{equation}
\label{eq:genpptightbindd}
\hat{H} = -J\sum_{j \in \mathbb{Z}} \sum_{a=1}^m \left(\hat{\psi}_{j,a}^+ \hat{\psi}_{j+1,a}^- +\hat{\psi}_{j+1,a}^+ \hat{\psi}_{j,a}^-\right).
\end{equation}
In contrast to the rest of this paper, our conclusions in this subsection will be valid for \emph{arbitrary} $R$-matrix parastatistics Eqs.~\eqref{EQ:ppc1} and ~\eqref{EQ:ppc2}, for which Eq.~\eqref{eq:genpptightbindd} results from a microscopic and spatially local spin model via a suitable and $R$-dependent generalization of the Jordan-Wigner transformation~\cite{Wang2025}. It will be simplest to define continuum Fourier-space operators~\footnote{Note that our Fourier convention in this section follows previous literature on second-quantized Wigner functions~\cite{Doyon_2017,essler2023short,mitscherling2026orbital} and therefore differs by a sign from the Fourier convention in Section~\ref{sec:bosonization}, which follows the literature on constructive bosonization~\cite{Haldane1981,constructive_bosonization}.} $\hat{\psi}^+_a(k) = \sum_{j \in \mathbb{Z}} e^{ikj}\hat{\psi}^+_{j,a}$ that satisfy the continuum version of the paraparticle commutation relations Eqs.~\eqref{EQ:ppc1} and \eqref{EQ:ppc2}, namely
\begin{align}
\nonumber
\hat{\psi}^-_a(k)\hat{\psi}^+_b(k') &= R^{ac}_{bd}\hat{\psi}^+_c(k')\hat{\psi}^-_d(k) + 2\pi \delta_{ab}\delta_{\mathrm{P}}(k-k'),\\
\hat{\psi}^+_a(k)\hat{\psi}^+_b(k') &= \sum_{c,d} R^{cd}_{ab} \hat{\psi}^+_c(k')\hat{\psi}^+_d(k),
\end{align}
where $\delta_{\mathrm{P}}(k)$ denotes the $2\pi$-periodic extension of the delta function.

In terms of these operators, the Hamiltonian can be written as
\begin{equation}
\hat{H} = \int_{-\pi}^{\pi} \frac{dk}{2\pi} h_{ab}(k) \hat{\psi}^+_a(k) \hat{\psi}^-_b(k)
\end{equation}
where the Bloch Hamiltonian $h_{ab}(k) = \varepsilon(k)\delta_{ab}$ and $\varepsilon(k) = -2J\cos(k)$ as above and gives rise to Heisenberg-picture time-evolution $\psi_a^+(k,t)=e^{i\varepsilon(k)t}\psi^+_{a}(k)$. This Hamiltonian is quadratic in paraparticle operators and therefore quantum integrable~\cite{Wang2025}. For example, it conserves the momentum-space occupation numbers $\hat{n}_a(k):= \hat{\psi}_a^+(k) \hat{\psi}_a^-(k)$ for each flavor $a=1,2,\ldots,m$ and all $k \in [-\pi,\pi)$. This also means that its large-scale hydrodynamic behavior is the ``generalized hydrodynamics'' of extensively many local conservation laws~\cite{castro2016emergent,bertini2016transport} rather than conventional hydrodynamics~\cite{alma991001731889705251,spohnlarge}.

To obtain this generalized hydrodynamics, we follow the Wigner-function method that has become standard for lattice models of non-interacting bosons~\cite{simoncelli2022wigner} and fermions~\cite{Doyon_2017,bastianello2018nonequilibrium,fagotti2017higher,essler2023short,mitscherling2026orbital}, which extends immediately to non-interacting paraparticles thanks to the simple Heisenberg-picture time evolution of the paraparticle operators noted above. Thus we define the second-quantized, matrix-valued Wigner operator
\begin{equation}
\label{eq:ppWignerOp}
\hat{W}_{ab}(x,k)= \int_{-\pi}^{\pi}\frac{dq}{2\pi} e^{iqx} \hat{\psi}^+_a(k-q/2)\hat{\psi}^-_{b}(k+q/2),
\end{equation}
its Heisenberg-picture time evolution $\hat{W}_{ab}(x,k,t)$, and the orbital Wigner function
\begin{equation}
w_{ab}(x,k,t) = \mathrm{tr}[\hat{\rho}\hat{W}_{ba}(x,k,t)]
\end{equation}
for the initial state in question. Since $h$ is proportional to the identity matrix in the present case, the matrix equation satisfied by $w$~\cite{cepellotti2021interband,mitscherling2026orbital} takes the single-band form~\cite{fagotti2017higher,essler2023short}
\begin{equation}
\partial_t w + v(k) \partial_x w + \frac{1}{24}v''(k)\partial_x^3 w = 0
\end{equation}
with corrections at order $\mathcal{O}(\partial_x^5)$, where $v(k)=\varepsilon'(k) = 2J\sin{k}$ denotes the group velocity.

Retaining only the leading term in this derivative expansion, equivalent to the ballistic or Euler scaling limit of hydrodynamics~\cite{spohnlarge}, and writing $\rho_a(x,k,t) := w_{aa}(x,k,t)$ for the diagonal components of this equation, we obtain free-streaming Boltzmann equations
\begin{equation}
\label{eq:Boltzmann}
\partial_t \rho_a(x,k,t) + v(k) \partial_x \rho_a(x,k,t) = 0, \quad a=1,2,\ldots,m,
\end{equation}
for $m$ decoupled flavors, with elementary solution by characteristics $\rho_a(x,k,t) =\rho_a(x-v(k)t,k,0)$.

Eq. \eqref{eq:Boltzmann} then predicts ballistic hydrodynamics and transport for all local~\footnote{In Ref.~\cite{Wang2025}, a ``local'' observable for paraparticles is defined to be a product of paraparticle bilinears $\hat{e}_{ij}$. According to this definition of locality, which is stricter than the definition in terms of locality in paraparticle indices that is implicit in this paper, locality guarantees flavor symmetry.} conserved charges of the tight-binding paraparticle chain Eq.~\eqref{eq:genpptightbindd}, for any choice of underlying $R$-matrix. This is ensured by the usual properties of the Wigner operator~\cite{hinarejos2012wigner,essler2023short,mitscherling2026orbital}. For example, the position marginals 
\begin{equation}
\label{eq:posmarg}
\int_{-\pi}^{\pi}\frac{dk}{2\pi}\hat{W}_{aa}(x,k) = \hat{n}_a(x), \quad x \in \mathbb{Z},
\end{equation}
perfectly coincide with the number density operator $\hat{n}_a(x):= \hat{\psi}_{x,a}^+\hat{\psi}_{x,a}^-$ for each flavor and each lattice site. This implies that Eq.~\eqref{eq:Boltzmann} yields predictions for the number density
\begin{equation}
\langle \hat{n}_a(x,t)\rangle \approx \int_{-\pi}^{\pi} \frac{dk}{2\pi}\rho_a(x,k,t)
\end{equation}
for each flavor, which will be accurate up to the errors incurred in the derivative expansion and in the specification of the initial state $\rho_a(x,k,0)$, which can be made arbitrarily small sufficiently near thermal equilibrium~\cite{spohnlarge,PhysRevLett.119.220604,mitscherling2026orbital}. Similarly, the exact momentum-space marginals
\begin{equation}
\sum_{x\in\mathbb{Z}}\hat{W}_{ab}(x,k) = \hat{\psi}_a^+(k)\hat{\psi}_b^-(k)
\end{equation}
imply that for any quasi-local and flavor-symmetric conserved charge $\hat{Q}[f] = \sum_{a=1}^m \int_{-\pi}^{\pi} \frac{dk}{2\pi}\, f(k) \hat{n}_a(k)$ of $\hat{H}$, which is parameterized by a smooth and periodic function $f(k)$, predictions for the local charge density $\hat{q}[f](x)$ such that $\hat{Q}[f] = \sum_{x\in\mathbb{Z}} \hat{q}[f](x)$ are given by
\begin{equation}
\label{eq:generalchargedens}
\langle \hat{q}[f](x,t) \rangle \approx \sum_{a=1}^m \int_{-\pi}^{\pi} \frac{dk}{2\pi} f(k) \rho_{a}(x,k,t),
\end{equation}
up to the sources of error mentioned above. For example, ballistic-scale predictions for the number density, number-current density and energy density can be obtained by setting $f(k)=1, \, v(k),\, \varepsilon(k)$ in Eq.~\eqref{eq:generalchargedens}, respectively.

Finally, we note that for initial states in local thermal equilibrium~\cite{spohnlarge,castro2016emergent,bertini2016transport,fagotti2019locally,Bouchoule_2022}, i.e. parameterized by smoothly varying temperatures and chemical potentials $\beta(x)$ and $\mu(x)$, the specification of $\rho_a(x,k,0)$ will depend on the underlying $R$ matrix. In the special case of Example 3 paraparticles, we have
\begin{equation}
\label{eq:initstate}
\rho_a(x,k,0) = \frac{1}{m+e^{\beta(x)(\varepsilon(k)-\mu(x))}}.
\end{equation}
Between them, Eqs.~\eqref{eq:Boltzmann}, \eqref{eq:generalchargedens} and \eqref{eq:initstate} fully characterize the ballistic-scale generalized hydrodynamics of chains of Example 3 paraparticles. Extensions to charges that break flavor symmetry, or initial states that are locally generalized Gibbs states rather than Gibbs states, are straightforward.
\subsection{Maassarani-Mathieu spin chains}
Let us next consider the hydrodynamics of an infinite Maassarani-Mathieu spin chain
\begin{equation}
\label{eq:infmm}
\hat{H} = -J\sum_{j\in\mathbb{Z}}\sum_{a=1}^m (\hat{y}_{j,a}^+\hat{y}_{j+1,a}^-+\hat{y}_{j+1,a}^+\hat{y}_{j,a}^-).
\end{equation}
Na{\"i}vely, one might expect that the Jordan-Wigner-type equivalence~\cite{Wang2025} between this model and Eq.~\eqref{eq:genpptightbindd} for Example 3 paraparticles implies that the generalized hydrodynamics of the spin-$S$ MM chains will coincide with the generalized hydrodynamics of the paraparticle chain, Eq.~\eqref{eq:Boltzmann}. In the limit of a single flavor $m=1$, this is indeed the case: the free Boltzmann equation for spinless Jordan-Wigner fermions is precisely the generalized hydrodynamics of the XX chain, with the hydrodynamics of the two types of string excitations that arise in the thermodynamic Bethe ansatz for the XX chain~\cite{takahashi1999thermodynamics} reconstructing the hydrodynamics of a single band of spinless fermions~\cite{bastianello2018nonequilibrium,Collura_2018,fagotti2017higher}. A direct way to see this from the derivation of paraparticle generalized hydrodynamics above is that when $m=1$, the position marginal of the Wigner operator Eq.~\eqref{eq:posmarg} coincides with the spin density,
\begin{equation}
\label{eq:locequivm=1}
\hat{n}_1(x) = \frac{1}{2}\left(\hat{\mathbbm{1}}-\hat{\sigma}^z_x\right) =  \hat{y}^+_{x,1}\hat{y}^-_{x,1}.
\end{equation}

However, for the cases $m \geq 2$ of interest in this paper, the local equivalence between spins and paraparticles breaks down. To see this, let $\hat{n}^S_{a}(x) := \hat{y}_{x,a}^+\hat{y}_{x,a}^-$ denote the local number-density operator corresponding to the spin degrees of freedom in Eq. \eqref{eq:infmm}, with $\hat{n}_a(x)$ the local paraparticle density as in the previous section. Then for $m \geq 2$, we have
\begin{equation}
\hat{n}_a(x) \neq \hat{n}^{S}_a(x),
\end{equation}
while the appropriate generalization of Eq.~\eqref{eq:locequivm=1} for $m\geq 1$ reads
\begin{equation}
\label{EQ:local_equivalence_generalized}
\sum_{a=1}^m \hat{n}_a(x) = \sum_{a=1}^m \hat{n}^S_a(x).
\end{equation}
More generally, we expect that any local conserved charge of the MM chain that is also local in the paraparticle language will be described by the generalized hydrodynamics derived in the previous section, and therefore propagate ballistically by Eq.~\eqref{eq:Boltzmann}. Examples of such charges include flavor-symmetric quantities such as the paraparticle charge density, the paraparticle current density and the local energy density~\cite{Wang2025}.

Examples of local conserved charges of the MM chains to which the latter conclusion would \emph{not} apply are charges with no flavor-symmetric component, for example $\hat{n}_2^S(x)-\hat{n}_1^S(x)$. An exact description of this flavor-symmetry-breaking hydrodynamics, in the spirit of Ref.~\cite{bulchandani2026microscopicallyexacttransportequation}, seems to require the construction of a Wigner operator whose spatial marginals recover operators $\hat{n}^S_a(x)$ that are local in the spin language, rather than operators $\hat{n}_a(x)$ that are local in the paraparticle language, as for our present microscopic definition Eq.~\eqref{eq:ppWignerOp}. Given their common physics, we expect this hydrodynamics to lie in the recently identified universality class of non-Gaussian and anomalous diffusion that characterizes spin transport in the infinitely repulsive Fermi-Hubbard chain~\cite{Krajnik_2022,Kormos_2022,Gamayun_2023,Gopalakrishnan_2024,Gopalakrishnan_2024_dirac,rekas2026spinsubdiffusionperturbedinfiniteu,moca2026spinchargesubordinationinfiniteusun,Fujimoto_2026,ishiyama2026exactanomalouscurrentfluctuations}. We leave a detailed characterization of non-flavor-symmetric hydrodynamics in the Maassarani-Mathieu chains, together with its connection to emergent paraparticles, as a challenge for future work.

\subsection{Microscopic check for MM chains}
Finally, we present one microscopic check of our predictions for the hydrodynamics of the paraparticle charge density $\hat{n}(x) = \sum_{a=1}^m \hat{n}_a(x) = \sum_{a=1}^m \hat{n}^S_a(x)$ in the MM chain, which is spatially local in both the spin and paraparticle languages. Specifically, we compute the dynamical structure factor of $\hat{n}(x)$ directly from the transport equation Eq.~\eqref{eq:Boltzmann} and compare this to the Euler scaling limit of the microscopic formula derived in Eq.~\eqref{EQ:fourier_modes_four_point_SF_BULK}.  A very similar analysis was performed for the Haldane-Shastry chain in Ref.~\cite{Bulchandani_2024}. We focus on half filling ($\mu=0$) for simplicity.

In order to obtain this hydrodynamic prediction, it suffices~\cite{kubo1957statistical,Bertini_2021} to study time evolution from the local-equilbrium initial state
\begin{equation}
\label{EQ:perturbedDM}
    \hat{\rho}_\epsilon = \frac{1}{Z(\epsilon)}\exp\left(-\beta\left(\hat{H}-\epsilon \sum_{ y \in \mathbb{Z} } f(y) \hat{n}(y) \right)\right),
\end{equation}
where $f(y)$ varies slowly on the lattice scale. Denote expectation values with respect to $\hat{\rho}_\epsilon$ by $\langle \ldots \rangle_{\epsilon}$ and the Kubo correlation function of ${\Delta \hat n(x) := \hat n(x) - \langle  \hat n \rangle_0}$ by $K_{nn}(x-y,t) := \frac{1}{\beta} \int^\beta_0 d\lambda \, \langle \Delta \hat n(x,t+i\lambda) \Delta \hat n(y,0)\rangle_{0}$. Fourier transforms in space and time are indicated by the arguments $q$ and $\omega$ respectively, i.e. $F(q,t) = \sum_{y}e^{-iq(x-y)}F(x-y,t)$ and $F(x,\omega) = \int_{-\infty}^{\infty} dt \, e^{i\omega t} F(x,t)$. To leading order in $\epsilon$, we have
\begin{equation}
    \label{EQ:kubo_hydro_relation}
    \lim_{\epsilon \to 0} \frac{1}{\beta \epsilon} \langle \Delta \hat n(x,t) \rangle_{\epsilon} = \sum_{y \in \mathbb{Z}} f(y) K_{nn}(x-y,t).
\end{equation}
In the hydrodynamic regime $|q| \ll 1$, the long-wavelength local equilibrium state with $f(y) = e^{i q y}$ probes the response function $K_{nn}(q,t) = \lim_{\epsilon \to 0}\frac{1}{\beta \epsilon} e^{-iqx}\langle \Delta \hat{n}(x,t) \rangle_{\epsilon}$ and the dynamical structure factor can be obtained from the identity~\cite{kubo1957statistical} $K_{nn}(q,\omega) = \left(\frac{1-e^{-\beta \omega}}{\beta \omega}\right) C_{nn}(q,\omega)$.

Writing $\rho(x,k,t) = \sum_{a=1}^m \rho_a(x,k,t)$ for the flavor-summed density of states, the local-equilibrium initial condition Eq.~\eqref{eq:initstate} that models Eq.~\eqref{EQ:perturbedDM} can be written as
\begin{equation}
\label{EQ:initial_condition_summed_marginal}
    \rho^{(\epsilon)}(x,k,0) = \frac{m}{m + e^{\beta(\varepsilon(k) - \epsilon f(x))}},
\end{equation}
and the free Boltzmann dynamics  Eq.~\eqref{eq:Boltzmann} implies that $\rho^{(\epsilon)}(x,k,t) =\rho^{(\epsilon)}(x - v(k)t,k,0)$. Thus the hydrodynamic prediction for $\langle \Delta \hat{n}(x,t)\rangle_{\epsilon}$ reads
\begin{align}
    \label{EQ:hydro_expectation}
    & \frac{1}{\beta \epsilon} \langle \Delta \hat{n}(x,t)\rangle_{\epsilon} =  \int_{- \pi}^{\pi} \frac{dk}{2 \pi} \frac{\left( \rho^{(\epsilon)}(x - v(k)t,k,0) - \rho^{(0)}(x,k,0) \right)}{\beta \epsilon} \nonumber \\
    & = \int_{- \pi}^{\pi} \frac{dk}{2 \pi} f(x - v(k)t)  \frac{1}{\beta} \frac{\partial}{\partial \mu} \left. \left( \frac{m}{m + e^{\beta(\varepsilon(k) - \mu)}} \right) \right|_{\mu = 0}
\end{align}
up to subleading corrections in $\beta\epsilon$. Defining $g(\varepsilon) := \frac{m e^{\beta\varepsilon}}{(m + e^{\beta\varepsilon})^2}$ and using Eq.~\eqref{EQ:kubo_hydro_relation} then yields a hydrodynamic prediction 
\begin{equation}
    \label{EQ:K_nn_hydro}
    K_{nn}(q,t) = \int_{- \pi}^{\pi} \frac{dk}{2 \pi} e^{-iq v(k)t} g(\varepsilon(k))~. 
\end{equation}
for the Kubo correlation function. 

Now consider the microscopic expression for $C_{nn}(r,t)$ in Eq.~\eqref{EQ:fourier_modes_four_point_SF_BULK}. In Fourier space,
\begin{equation}
C_{nn}(q,t) =\int_{-\pi}^{\pi} \frac{dk}{2\pi} e^{i(\varepsilon(k+q)-\varepsilon(k))t} n_{k+q}(1-n_k).
\end{equation}
Expanding in $q$ and taking the Euler scaling limit $q\to 0$, $t\to \infty$ with $qt$ fixed, we find that
\begin{equation}
\label{eq:C_nn_Euler}
C_{nn}(q,t) \sim \int_{-\pi}^{\pi} \frac{dk}{2\pi} e^{iq v(k)t} n_{k}(1-n_k).
\end{equation}
Since $n_k(1-n_k) = g(\varepsilon(k))$ and $n_k, \, v(k)$ are even in $k$, this matches the hydrodynamic prediction in Eq.~\eqref{EQ:K_nn_hydro} for $K_{nn}(q,t)$. Finally the equivalence $C_{nn}(q,\omega) \approx K_{nn}(q,\omega)$ in the hydrodynamic~\cite{Damle_1997} regime of frequencies $\beta\omega \ll 1$ demonstrates that Eqs.~\eqref{EQ:K_nn_hydro} and \eqref{eq:C_nn_Euler} yield the same prediction for the Euler-scale hydrodynamics of $C(q,\omega)$, namely
\begin{align}
\label{EQ:final_kubo_frequency_space}
    &C_{nn}(q,\omega) \approx K_{nn}(q,\omega) \approx \nonumber \\
    & \Theta \left( 4J^2 - \frac{\omega^2}{q^2} \right) \frac{g \left( \sqrt{4J^2 - \frac{\omega^2}{q^2}} \right) + g \left( - \sqrt{4J^2 - \frac{\omega^2}{q^2}} \right)}{\sqrt{4J^2 q^2 - \omega^2}}
\end{align}
for $q, \, \beta\omega \ll 1$.

\section{Discussion}
\label{sec:conclusion}
The finding of Ref.~\cite{Wang2025} that spatially local quantum many-body systems can realize emergent paraparticle excitations opens up a new paradigm in condensed matter physics. While emergent paraparticles in two or more spatial dimensions have been shown to yield a resource for certain quantum communication tasks~\cite{wang2025secretcommunicationgameshierarchy,wang2026_secret_communication_chlng}, the broader physical implications of emergent paraparticles remain little explored beyond the simplest setting of Example 3 paraparticles in one dimension~\cite{Wang2025,villegas_bosonization,schuricht_sirker,kim2026analogquantumsimulationparaparticle}. Even in this simplest of cases, only the thermodynamic signatures of paraparticle statistics~\cite{Wang2025,schuricht_sirker,kim2026analogquantumsimulationparaparticle} and the conventional Luttinger-liquid physics~\cite{villegas_bosonization,schuricht_sirker} of their charge dynamics has been addressed.

We have extended these initial observations to a thorough account of the low-energy physics of the spin chains realizing Example 3 paraparticles. First, we pointed out that these spin chains coincide with the Maassarani-Mathieu family of integrable spin chains~\cite{maassarani1998n}. This directly connects emergent paraparticles to the mature theory of quantum integrability. On the one hand, this raises the theoretical question of how Bethe quasiparticles in the MM chains are related to paraparticles. On the other hand, it reveals a new method for exactly solving the MM chains that completely bypasses Bethe-ansatz techniques. As an illustration of the latter point, we derived the transverse, static ground-state correlation functions for the MM chain solely from the paraparticle operator algebra and the corresponding~\cite{wang2026rparastatisticsifoundation} notion of Wick's theorem, providing an alternative to technically challenging Bethe-ansatz approaches for $m=2$ flavors~\cite{abarenkova2001correlators}.

Second, we have refined various previous assertions about the low-energy physics of the MM chains, which has so far been characterized as a conventional Luttinger liquid phase in the literature~\cite{villegas_bosonization,schuricht_sirker,kim2026analogquantumsimulationparaparticle}. Most importantly, we have pointed out that this is \emph{not} in fact a conventional Luttinger liquid phase, but instead realizes a ``flavor-incoherent Luttinger-liquid'' state of matter. In particular, this establishes \emph{incoherence}, i.e. the exponential decay of transverse correlations with the asymptotic functional form predicted by our Eq.~\eqref{EQ:large_x_toepltiz_asymptotics}, as one possible experimental signature of Example 3 paraparticles, that is sharply qualitatively distinct from the case of spinless fermions $m=1$, unlike e.g. thermodynamic properties or correlations in the charge sector. 

As a corollary of this analysis, we corrected a previous claim that the linearly dispersing Luttinger model for Example 3 paraparticles can only be bosonized at low temperature~\cite{villegas_bosonization}, which is inconsistent with the equivalence between low-energy Example 3 paraparticles and bosons that is implicit in Ref.~\cite{schuricht_sirker}. We resolved this contradiction by generalizing Haldane's constructive bosonization approach~\cite{Haldane1981} to Example 3 paraparticles, yielding a bosonic prescription for obtaining correlation functions of the paraparticle Luttinger model at \emph{all} temperatures. This in turn provides an explicit construction of a paraparticle field theory in terms of a conventional bosonic free field theory, with potentially broader field-theoretic implications.

One question arising from this analysis is how to obtain our asymptotic expression for the transverse correlation functions in the MM chain Eq.~\eqref{EQ:large_x_toepltiz_asymptotics} from a purely field-theoretic viewpoint, without the intermediate microscopic calculations in Appendix~\ref{app:exact_spin_corrlns}. This is related to the question of how to express physically realistic perturbations to the MM chain, as would arise e.g. in an AMO experiment, in terms of bosonic fields, given that such perturbations will generically break flavor symmetry and therefore be accompanied by generalized Jordan-Wigner strings according to Eq.~\eqref{EQ:spins_in_terms_of_paraparticles}. It appears to us that both these problems must be solved in order to conclusively determine the regime of stability of the flavor-incoherent Luttinger-liquid phase of matter conjectured above. A specific difficulty is that unlike its spinless fermionic counterpart~\cite{Giamarchi2004QuantumPI}, the recurrence relation Eq.~\eqref{EQ:M_j_definition} does not seem to admit a simple continuum formulation.

Finally, we have shown that the concept of ``orbital Wigner functions'', originally developed for multi-band fermionic systems~\cite{cepellotti2021interband,mitscherling2026orbital}, is ideally suited for an exact, microscopic derivation of the generalized hydrodynamics of multiple flavors of non-interacting paraparticles, demonstrating that the latter is generically ballistic regardless of the underlying $R$-matrix. In the context of MM spin chains, we have further shown that this yields an exact account of hydrodynamics of certain flavor-symmetric conserved charges, but is silent on the hydrodynamics of the $m-1$ linearly independent degrees of freedom that have no flavor-symmetric component, which we conjecture to lie instead in a recently identified universality class of anomalous, non-Gaussian diffusion~\cite{Krajnik_2022,Kormos_2022,Gamayun_2023,Gopalakrishnan_2024,Gopalakrishnan_2024_dirac,rekas2026spinsubdiffusionperturbedinfiniteu,moca2026spinchargesubordinationinfiniteusun,Fujimoto_2026,ishiyama2026exactanomalouscurrentfluctuations}. This exposes an intriguing tension between observables that are local in the paraparticle language versus observables that are local in the spin language, which merits further investigation.

Having summarized our theoretical results, we now briefly address their possible experimental consequences. The chain of three-level systems that defines the spin-$1$ MM chain, see Fig.~\ref{fig:schematic}, is well suited to experimental realizations on current analog quantum simulators~\cite{Boll2016,Parsons2016,Hilker2017,Sundar2018,Sundar2019,Sylvian2019,bragg_spectroscopy_paper}, with the main experimental requirement being the capacity to prepare arrays of three-level systems and tunable patterns of nearest-neighbor hopping between them. Precisely such effective Hamiltonians were realized very recently in a grid of superconducting qubits~\cite{kim2026analogquantumsimulationparaparticle}. The latter experiment probed the thermodynamics of a single paraparticle state and the exchange of two paraparticles in a three-site chain. Our analysis in this paper focuses instead on regimes of many paraparticles at zero temperature. While regimes of many paraparticles are accessible in principle with many superconducting qubits, the states realized naturally in such systems (including the three-site chain in Ref.~\cite{kim2026analogquantumsimulationparaparticle}) are few-paraparticle excitations of a ``Bethe pseudovacuum''~\cite{pozsgay2021integrable} reference state $|0\rangle^{\otimes n}$. In contrast, ultracold atomic systems are typically better suited for realizing true low-temperature states of the quantum Hamiltonians that they simulate~\cite{bragg_spectroscopy_paper}, which are generically highly entangled and exhibit non-zero quasiparticle density, in contrast to the unentangled and zero-density pseudovacuum state. The flavor-incoherent Luttinger-liquid physics that we identify in this paper pertains to such entangled, zero-temperature ground states, rather than near-pseudovacuum states, and we therefore expect it to be most relevant to ultracold atomic realizations of the Hamiltonian depicted in Fig.~\ref{fig:schematic}. 

Our results further imply that both static and dynamic correlations in the charge sector of these models are free-fermion like, and therefore not suitable for diagnosing emergent paraparticles. We instead propose flavor-symmetry-breaking correlation functions, such as the static transverse correlation function we compute in Eq.~\eqref{EQ:large_x_toepltiz_asymptotics}, as a probe of emergent paraparticle physics in these models that might be accessible to e.g. Bragg-scattering measurements of correlation functions~\cite{bragg_spectroscopy_paper,cavazos2023thermal}. Looking forward, we anticipate that dynamical regimes of such flavor-symmetry-breaking correlation functions will be most likely to reveal clear signatures of emergent paraparticle physics.

To conclude, we have shown that the simplest known models realizing emergent paraparticles yield a solvable model of a flavor-incoherent Luttinger-liquid phase, with the solubility of quadratic paraparticle Hamiltonians both providing a novel lens on incoherent Luttinger-liquid physics that fundamentally differs from existing approaches~\cite{berkovich1991temperature,cheianov2004nonunitary,fiete_balents_incoherent_luttinger_prl} and yielding an unexpected generalization of Haldane's bosonization identity. The emergence of such rich physics from this simple case suggests that generalizations to more complex paraparticle statistics and higher spatial dimensions may hold further surprises in store.

\section{Acknowledgments}
We thank I. Chen, J. Desroches, M. Foster, G.B. Jo, H. Pu and S. Ryu for helpful discussions. We especially thank K.R.A. Hazzard and R.G. Hulet for numerous stimulating conversations that motivated this work. We also thank K.R.A. Hazzard for comments on the manuscript.



\appendix

\section{The MPO Jordan-Wigner transformation for Example 3 paraparticles \label{app:mpo_jordan_wigner}}
In this Appendix, we provide the technical background needed to obtain exact ground-state correlation functions of the MM spin chain. In Section \ref{app:inverting_JWT}, we derive the explicit mapping from paraparticle operators to spin operators for Example 3 paraparticles, Eq.~\eqref{EQ:spins_in_terms_of_paraparticles}, which non-trivially inverts the generalized Jordan-Wigner transformation Eq.~\eqref{EQ:paraparticle_JWT_Wang} and will be essential for computing correlation functions of the MM chain. We establish in Section \ref{app:bulk_limit_is_safe} that the complexity of evaluating static, transverse, ground-state correlations $\langle y^+_{j+x,a} y^-_{j,b} \rangle$ for the open MM chain Eq.~\eqref{EQ:spin_chain} only depends on the spatial separation $x$. Finally, we derive an exact Toeplitz determinant formula for these transverse correlation functions, Eq.~\eqref{EQ:y^p_y^m_cf}, in Section \ref{app:exact_spin_corrlns}.
\subsection{Spins in terms of paraparticles}
\label{app:inverting_JWT}
The MPO Jordan-Wigner transformation introduced by Wang and Hazzard in Ref.~\cite{Wang2025} expresses paraparticles in terms of spins, see Eq.~\eqref{EQ:paraparticle_JWT_Wang} of the main text. For the analysis in this paper, it will be useful to invert this mapping and obtain an expression for spins in terms of paraparticles. 

To this end, first note that contracting with $T^{-}_1$ in Eq.~\eqref{EQ:paraparticle_JWT_Wang} implies
\begin{equation}    \label{EQ:invert_JWT_step_1}
    \hat \psi^{+}_{j,a_1} T^-_{1,a_1 a_2} = T^+_{2,a_2 b_2} T^+_{3,b_2 b_3} \ldots T^+_{j-1,b_j b_{j-1}} \hat y^+_{j,b_{j-1}},
\end{equation}
where repeated indices are summed over. Iterating yields 
\begin{equation}
\label{EQ:invert_JWT_step_j-1}
    \hat{y}^+_{j,a_j} = \hat \psi^{+}_{j,a_1} T^-_{1,a_1 a_2} T^-_{2,a_2 a_3} \ldots T^-_{j-1,a_{j-1},a_j}.
\end{equation}
Since $\hat y^+_{1,a} = \hat \psi^{+}_{1,a}$ by Eq.~\eqref{EQ:paraparticle_JWT_Wang}, this yields the desired expression for spin operators in terms of paraparticle operators, at least in principle.

To obtain an explicit formula for Example 3 paraparticles, first note that in this case
\begin{equation}
    \label{EQ:Ex.3_T^-_op}
    T^-_{j,ab} = \delta_{ab}(\hat{\mathbbm{1}} - \hat{n}_j) - \hat{y}^+_{j,b} \hat{y}^-_{j,a}.
\end{equation}
It follows by a direct calculation and the paraparticle anticommutation relation Eq.~\eqref{EQ:parastatistical_CRs_2} that
\begin{align}
\hat y^+_{2,a_2} = \hat \psi^{+}_{2,a_1} T^-_{1,a_1 a_2} = \mathcal{M}_1[\psi_{2,a_2}^+],
\end{align}
with $\mathcal{M}_1$ defined as in Eq.~\eqref{EQ:M_j_definition}. By the same reasoning,
\begin{equation}
\label{EQ:base_case}
\hat{\psi}_{j,a_1}T^-_{1,a_1,a_j} = \mathcal{M}_1[\hat{\psi}^+_{j,a_j}]
\end{equation}
for any $j \geq 2$. Before deriving an expression for spins in terms of paraparticles, it will be useful to collect some general properties of the superoperators $\mathcal{M}_j$. We first identify a special case in which $\mathcal{M}_j$ preserves operator composition.
\begin{lemma}
    For operators $\hat A, \hat B$ such that $[\hat B,\hat n_j] = 0$, 
    \begin{equation}
    \label{EQ:M_j_composition}
        \mathcal{M}_j [\hat A \hat B] = \mathcal{M}_j[ \hat A] \mathcal{M}_j[ \hat B ].
    \end{equation}
\end{lemma}
\begin{proof}
We have
\begin{align}
& \mathcal{M}_j[ \hat A] \mathcal{M}_j[ \hat B ] \nonumber \\ 
& = \left( \hat A (\hat{\mathbbm{1}} - \hat n_j) + \hat \psi^{+}_{j,a} \hat A \hat \psi^{-}_{j,a} \right) \left( \hat B (\hat{\mathbbm{1}} - \hat n_j) + \hat \psi^{+}_{j,b} \hat B \hat \psi^{-}_{j,b} \right) \nonumber \\
& = \hat A \hat B (\hat{\mathbbm{1}}- \hat n_j)^2 + \hat A (\hat{\mathbbm{1}}- \hat n_j) \hat \psi^{+}_{j,b} \hat B \hat \psi^{-}_{j,b} \nonumber \\ 
& + \hat \psi^{+}_{j,a} \hat A \hat \psi^{-}_{j,a} (\hat{\mathbbm{1}} - \hat n_j) \hat B + \hat \psi^{+}_{j,a} \hat A \hat \psi^{-}_{j,a} \hat \psi^{+}_{j,b} \hat B \hat \psi^{-}_{j,b},\label{EQ:M_jM_j_mess}
\end{align}
where in the last line we used our assumption on $\hat{B}$. For Example 3 paraparticles, it follows by the microscopic definition of the paraparticle operators Eq.~\eqref{EQ:paraparticle_JWT_Wang} that $(\hat{\mathbbm{1}} - \hat{n}_j) \hat \psi^{+}_{j,a} = \hat{\psi}^{-}_{j,a}(\hat{\mathbbm{1}} - \hat n_j) = 0$, which ensures that the cross-terms vanish. Moreover, the fact that $\hat{\mathbbm{1}}-\hat{n}_j$ is a projection operator in this case implies that 
\begin{equation}
\mathcal{M}_j[\hat{A}]\mathcal{M}_j[\hat{B}] = \hat{A}\hat{B}(\hat{\mathbbm{1}}-\hat{n}_j) + \hat \psi^{+}_{j,a} \hat A \hat \psi^{-}_{j,a} \hat \psi^{+}_{j,b} \hat B \hat \psi^{-}_{j,b}~.
\end{equation}
Finally, Eq.~\eqref{EQ:paraparticle_JWT_Wang} yields $\hat{\psi}^{-}_{j,a} \hat{\psi}^{+}_{j,b} = \delta_{ab}(\hat{\mathbbm{1}}-\hat{n}_j)$ and the result follows by our assumption on $\hat{B}$.
\end{proof}
It will also be useful to note that $\mathcal{M}_i[\hat{\mathbbm{1}}] = \hat{\mathbbm{1}}$ and that for $i \neq j$, $\mathcal{M}_i[\hat n_j] = \hat n_j$ because $[\hat n_i , \hat \psi^{\pm}_{j,a}]=0$. Together, these results imply that
\begin{equation}
\label{EQ:presoneminusn}
\mathcal{M}_i[(\hat{\mathbbm{1}}-\hat{n}_j)] = (\hat{\mathbbm{1}}-\hat{n}_j), \quad i \neq j.
\end{equation}
Finally, a direct calculation reveals that $\mathcal{M}_i$ can commute with Hermitian conjugation, provided the operator it acts on commutes with the local occupation number:
\begin{equation}
\label{EQ:hermitian}
\mathcal{M}_i[\hat{O}]^\dagger = \mathcal{M}_i[\hat{O}^\dagger] \quad \mathrm{if} \quad [\hat{n}_i,\hat{O}]=0.
\end{equation}
With these facts in hand, we obtain the following explicit prescription for expressing spin operators recursively in terms of paraparticle operators. It is simplest to state the result for a semi-infinite chain, with the understanding that finite, open chains of $N$ sites correspond to truncating $n \leq m \leq N$ in what follows, which has no effect on the induction step.
\begin{theorem}
\label{theorem:recursion}
Let $P(n)$ denote the statement that
\begin{align}    \label{EQ:inductive_hypothesis}
\hat{\psi}^{+}_{m,a_1} T^-_{1,a_1 a_2} \ldots T^-_{n-1,a_{n-1} a_{n}} = \mathcal{M}^{\leq{n-1}}[\hat{\psi}^{+}_{m,a_n}]\end{align}
    for all $m \geq n$, where $\mathcal{M}^{\leq{n-1}}$ denotes the superoperator that acts on operators $\hat{O}$ as
    \begin{equation}
    \mathcal{M}^{\leq{n-1}}[\hat{O}] = \mathcal{M}_{1}[\ldots \mathcal{M}_{n-1} [ \hat{O}] \ldots]
    \end{equation}
    and $\mathcal{M}^{\leq 0}$ is the identity. Then $P(n)$ is true for all $n \geq 1$.
\end{theorem}

\begin{proof}
First note that $P(1)$ holds trivially and $P(2)$ holds by Eq.~\eqref{EQ:base_case}. We proceed by induction. Therefore suppose that $P(n)$ holds for some $n \geq 2$. We would like to show that
\begin{align}    
\hat{\psi}^{+}_{m,a_1} T^-_{1,a_1 a_2} \ldots T^-_{n,a_{n} a_{n+1}} = \mathcal{M}^{\leq n}[\psi^{+}_{m,a_{n+1}}]
\end{align} for all $m \geq n+1$. By $P(n)$, the factor of
$\hat{\psi}^{+}_{m,a_1} T^-_{1,a_1 a_2} T^-_{2,a_2 a_3} \ldots T^-_{n-1,a_{n-1} a_{n}}$ that appears on the left-hand side of this expression can be written as $\mathcal{M}^{\leq{n-1}}[\hat{\psi}^{+}_{m,a_n}]$, and it will be useful to express $T^-_{n,a_na_{n+1}}$ in the same form. To this end, note that by Eq.~\eqref{EQ:invert_JWT_step_j-1} and $P(n)$, it follows that $\hat{y}_{n,a_n}^+ = \mathcal{M}^{\leq n-1}[\psi^{+}_{n,a_n}]$ and moreover, $\hat{y}_{n,a_n}^- = \mathcal{M}^{\leq n-1}[\psi^{-}_{n,a_n}]$ by Eq.~\eqref{EQ:hermitian}. Thus
\begin{align}
\nonumber
&T^-_{n,a_n,a_{n+1}} \\
\nonumber
&= \delta_{a_na_{n+1}}(\hat{\mathbbm{1}}-\hat{n}_n)-\hat{y}_{n,a_{n+1}}^+\hat{y}_{n,a_n}^- \\
&= \mathcal{M}^{\leq n-1}[\delta_{a_na_{n+1}}(\hat{\mathbbm{1}}-\hat{n}_n)-\hat{\psi}_{n,a_{n+1}}^+\hat{\psi}_{n,a_n}^-],
\end{align}
where in going to the third line, we repeatedly used Eq.~\eqref{EQ:M_j_composition}, Eq.~\eqref{EQ:presoneminusn} and linearity of the superoperators $\mathcal{M}_j$. It follows that
\begin{align}
\nonumber
&\hat{\psi}^{+}_{m,a_1} T^-_{1,a_1 a_2} \ldots T^-_{n,a_{n} a_{n+1}} \\
\nonumber
&= \mathcal{M}^{\leq n-1}[\hat{\psi}_{m,a_n}^+]\mathcal{M}^{\leq n-1}[\delta_{a_na_{n+1}}(\hat{\mathbbm{1}}-\hat{n}_n)-\hat{\psi}_{n,a_{n+1}}^+\hat{\psi}_{n,a_n}^-] \\
\nonumber 
&= \mathcal{M}^{\leq n-1}[\hat{\psi}_{m,a_{n+1}}^+(\hat{\mathbbm{1}}-\hat{n}_n)+\hat{\psi}_{n,a_{n}}^+\hat{\psi}_{m,a_{n+1}}^+\hat{\psi}_{n,a_n}^-] \\
&= \mathcal{M}^{\leq n}[\hat{\psi}^+_{m,a_{n+1}}]
\end{align}
where we used the composition rule Eq.~\eqref{EQ:M_j_composition} and the paraparticle anticommutation relation Eq.~\eqref{EQ:parastatistical_CRs_2} to obtain the third line. Thus $P(1)$ and $P(2)$ hold, and $P(n)$ implies $P(n+1)$ for all $n\geq 2$. The result follows by induction.
\end{proof}

\begin{corollary}
Spin operators can be expressed in terms of paraparticle operators by recursive application of the superoperators $\mathcal{M}_j$, as
\begin{equation}
    \hat y^+_{n,a} = \mathcal{M}_1 [\ldots \mathcal{M}_{n-1}[ \hat \psi^{+}_{n,a} ]\ldots].
\end{equation}
\end{corollary}
\begin{proof}
Follows by Eq.~\eqref{EQ:invert_JWT_step_j-1} and taking $m=n$ in the statement of Theorem~\ref{theorem:recursion}.
\end{proof}

\subsection{Ground-state expectation values of paraparticle strings\label{app:bulk_limit_is_safe}}
We first explain the structure of zero-temperature $2n$-paraparticle correlation functions for the finite chain Eq.~\eqref{EQ:paraparticle_spin_chain}. Throughout this section, $\langle\ldots\rangle$ will denote zero-temperature expectation values. Note that by flavor degeneracy, this zero-temperature state will generically be a maximally mixed state of distinct paraparticle Fermi seas. Since states with distinct paraparticle occupancies are orthogonal, we require an equal number of creation and annihilation operators to obtain a non-zero result. For simplicity, we consider only ``normal ordered" string of paraparticle operators, where for the purposes of this section, ``normal ordering'' refers to strings for which all $\psi^+$ operators are left of all $\psi^-$ operators. We will use these to sketch an inductive argument that the complexity of evaluating $\langle y^+_{j+x,a} y^-_{j,b} \rangle$ only depends on $x$, specifically that Eq.~\eqref{EQ:important_JW_string_property} is true.

Let us first write zero-temperature two-point paraparticle correlation functions as
\begin{align}
    & \label{EQ:ex3_wick_1} \langle \hat \psi^{+}_{x,a} \hat \psi^{-}_{y,b} \rangle = \frac{\delta_{ab}}{m} G_{x,y}. 
\end{align}
Non-normal-ordered correlation functions follow from the commutation relation Eq.~\eqref{EQ:parastatistical_CRs_1}: ${\langle \hat \psi^{-}_{y,b}  \hat \psi^{+}_{x,a} \rangle = \delta_{ab} \left( \delta_{x,y} - G_{x,y} \right)}$. For a general normal-ordered string,
\begin{align}
    \label{EQ:psi+psi-_string_cf_T=0}
    & \langle \hat \psi^{+}_{x_1,a_1} \ldots \hat \psi^{+}_{x_n,a_n} \hat \psi^{-}_{y_n,b_n} \ldots \hat \psi^{-}_{y_1,b_1}  \rangle = \\
    & \left( \frac{\delta_{a_1 b_1}}{m} \ldots \frac{\delta_{a_n , b_n}}{m} \right) \sum_{P}(-1)^{\mathrm{Wick}(P)} \prod_{j} G_{x_{j},y_{P(j)}}, \nonumber
\end{align}
where $\mathrm{Wick}(P) \in \{ 0,1 \}$ captures the sign of the permutation $P$, just as for ordinary spinless fermions. 

We briefly sketch how to derive this expression, which first requires a Fourier transform to momentum space, and refer to Ref.~\cite{wang2026rparastatisticsifoundation} for a more comprehensive discussion of how Wick's theorem generalizes to paraparticles. The basic idea can be motivated by studying the action of a two-momentum-mode string $\hat \psi^{-}_{k_2,\eta_2}\hat \psi^{-}_{k_1,\eta_1}$ on a given ground state. It follows from parastatistical commutation relations Eqs.~\eqref{EQ:parastatistical_CRs_1}and \eqref{EQ:parastatistical_CRs_2} and using the same notation as Eq.~\eqref{EQ:n_filled_dirac_sea_states} that
\begin{align}
\label{EQ:two_mode_annhilation}
& \hat \psi^{-}_{k_2,\eta_2} \hat \psi^{-}_{k_1,\eta_1} \ket{\{ a_0 , a_{-1}, \ldots\}} = \delta_{a_0 \eta_1} \delta_{a_{-1} \eta_2} \nonumber \\
& (-1)^{n_1+n_2} \mathrm{sign}(P_{n_1,n_2}) \Theta(k_F - k_1) \Theta(k_F - k_2) \nonumber \\
& \ket{ \{ a_{-2} , a_{-3}, \ldots\} \setminus \{ k_1 , k_2 \}}, 
\end{align}
where $k_{a} = \frac{\pi n_a}{N+1}$, $P_{n_1,n_2}$ is a permutation of indices $n_1, n_2$ taken to have sign $+1$ if ${n_1 > n_2}$ (${n_1=n_2}$ trivially yields zero) and $\Theta(x)$ denotes the Heaviside step function. The state $\ket{ \{ a_{-2} , a_{-3}, \ldots\} \setminus \{ k_1 , k_2 \} }$ is obtained from the Fermi sea by excluding momentum modes $k_1$ and $k_2$ and flavors $a_0$ and $a_{-1}$. To arrive at Eq.~\eqref{EQ:two_mode_annhilation}, one can first move modes $k_1$ and $k_2$ to the front of the Fermi sea -- using the parastatistical commutation relation Eq.~\eqref{EQ:parastatistical_CRs_2} to keep track of the sign picked up in permuting the momentum indices -- then annihilating the respective modes by applying $\hat \psi^{-}_{k_{1/2},\eta_{1/2}}$. Eq.~\eqref{EQ:two_mode_annhilation} straightforwardly generalizes to $n$ annihilation operators. The latter expression and its Hermitian conjugate can be used to establish Eq.~\eqref{EQ:psi+psi-_string_cf_T=0} by expressing the left-hand side of this equation in Fourier space, computing the inner products explicitly and summing over all indices of the flavor strings $\{ a_0 , \ldots \}$ while retaining the degeneracy factor $m^{\mathcal{N}}$ in the denominator of the zero-temperature density matrix. This picks out a fixed pairing of flavor indices, which multiplies a spinless-fermion-type $2n$-point correlation function, resulting in Eq.~\eqref{EQ:psi+psi-_string_cf_T=0}.

We would like to use Eq.~\eqref{EQ:psi+psi-_string_cf_T=0} to compute $\langle \hat y^+_{j+x,a} \hat y^-_{j,b}  \rangle$. First note that Eq.~\eqref{EQ:hermitian} yields $
\hat{y}^-_{j,b} = \mathcal{M}^{\leq j-1}[\hat{\psi}^-_{j,b}]$. Thus
\begin{align}    
\nonumber
& \hat{y}^+_{j+x,a} \hat{y}^-_{j,b} 
= \mathcal{M}^{\leq j+x-1}[\hat{\psi}_{j+x,a}^+] 
\mathcal{M}^{\leq j-1}[\hat{\psi}^-_{j,b}] 
  \\
\nonumber
  &= \mathcal{M}^{\leq j-1}\left[\mathcal{M}_{j}[\ldots \mathcal{M}_{j+x-1}[\hat{\psi}_{j+x,a}^+]\ldots]\right] 
\mathcal{M}^{\leq j-1}[\hat{\psi}^-_{j,b}]\\
\nonumber 
&=\mathcal{M}^{\leq j-1}\left[\mathcal{M}_{j}[\ldots \mathcal{M}_{j+x-1}[\hat{\psi}_{j+x,a}^+]\ldots]\hat{\psi}^-_{j,b}\right] \\
&=\mathcal{M}^{\leq j-1}\left[\mathcal{M}_{j+1}[\ldots \mathcal{M}_{j+x-1}[\hat{\psi}_{j+x,a}^+]\ldots]\hat{\psi}^-_{j,b}\right].
\end{align}
where to obtain the third line we used Eq.~\eqref{EQ:M_j_composition} and to obtain the fourth we used the fact that $\mathcal{M}_j[\hat A] \hat \psi^{-}_{j,b} = \hat A \hat \psi^{-}_{j,b}$. Let
\begin{equation}
    \label{EQ:inner_JW_expansion}
   \hat S_{j+x,j} := \mathcal{M}_{j+1}[ \ldots \mathcal{M}_{j+x-1}[ \hat \psi^{+}_{j+x,a} ] \ldots ] \hat \psi^{-}_{j,b}.
\end{equation}
To establish Eq.~\eqref{EQ:important_JW_string_property}, it remains to show that
\begin{equation}
    \label{EQ:assertion_S}
     \langle \mathcal{M}^{\leq j-1}[\hat S_{j+x,j}] \rangle = \langle \hat S_{j+x,j} \rangle.
\end{equation}
Upon expanding $\hat{S}_{j+x,j}$ with the definition of $\mathcal{M}_j$ (Eq.~\eqref{EQ:M_j_definition}), we see that it is a sum of terms with the following generic form: 
\begin{align}
    \label{EQ:T_P,P'_defn}
    & \hat T_{l,l'} := (-1)^{l'} \hat \psi^{+}_{i_1,a_1}  \ldots \hat \psi^{+}_{i_l,a_l} \hat \psi^{+}_{j+x,a} \left( \hat n_{i'_1} \ldots \hat n_{i'_{l'}} \right) \times \nonumber \\
    & \ \ \ \ \ \ \ \ \ \ \ \ \hat \psi^{-}_{i_l,a_l} \ldots \hat \psi^{-}_{i_1,a_1}  \hat \psi^{-}_{j,b}. 
\end{align}
So it is sufficient to show the following.
\begin{lemma}
\begin{equation}
    \label{EQ:assertion_T}
    \langle \mathcal{M}^{\leq j-1}[\hat{T}_{l,l'}]\rangle = \langle \hat{T}_{l,l'} \rangle.
\end{equation}
\end{lemma}
\begin{proof}
    \textit{(sketch)} By commutativity of $\hat n_i$ with $\hat \psi^{\pm}_{j \neq i, a}$, we can rewrite the product of $\hat n$ on different sites in manifestly normal ordered form
\begin{equation}
\label{EQ:n_product_normal_ordered}
    \hat n_{i'_1} \ldots \hat n_{i'_{l'}} = \hat \psi^{+}_{i'_1,b_1} \ldots \hat \psi^{+}_{i'_{l'},b_{l'}} \hat \psi^{-}_{i'_{l'},b_{l'}} \ldots  \hat \psi^{-}_{i'_1,b_1}.
\end{equation}
Consider the base case 
\begin{equation}
    \label{EQ:outerstring_base_case_induction}
    \langle \mathcal{M}_1[\hat{T}_{l,l'}] \rangle =  \langle \hat{T}_{l,l'}  \rangle + \langle \hat{\psi}^{+}_{1,\eta_1} \hat T_{l,l'} \hat{\psi}^{-}_{1,\eta_1} \rangle - \langle \hat{T}_{l,l'} \hat n_1  \rangle.
\end{equation}
We focus on the $\hat{T}_{l,l'} \hat{n}_1$ term. Expressing the product of $\hat{n}$ operators in normal ordered Eq.~\eqref{EQ:n_product_normal_ordered} yields 
\begin{align}
    & \hat T_{l,l'} \hat n_1 = (-1)^{l'} \hat \psi^{+}_{i_1,a_1}  \ldots \hat \psi^{+}_{i_l,a_l} \hat \psi^{+}_{j+x,a} \times \nonumber \\
    & \left( \hat \psi^{+}_{1,\eta_1} \hat \psi^{+}_{i'_1,b_1} \ldots  \hat \psi^{-}_{i'_1,b_1} \hat \psi^{-}_{1,\eta_1} \right) \hat \psi^{-}_{i_l,a_l} \ldots \hat \psi^{-}_{i_1,a_1}  \hat \psi^{-}_{j,b}. 
\end{align}
Using the parastatistical commutation relation Eq.~\eqref{EQ:parastatistical_CRs_2}, we move the index ``1'' to the left (right) most operator of $\hat{\psi}^{+}$ ($\hat{\psi}^-$) substrings, by a sequence of nearest-neighbour swaps whose signs cancel pairwise:
\begin{align}
\label{EQ:rewrite_string_base_case}
    & \hat T_{l,l'} \hat n_1 = (-1)^{l'} \hat \psi^{+}_{1,a_1}  \ldots \hat \psi^{+}_{i_{l-1},a_l} \hat \psi^{+}_{i_l,a} \times \nonumber \\
    & \left( \hat \psi^{+}_{j+x,\eta_1} \hat \psi^{+}_{i'_1,b_1} \ldots  \hat \psi^{-}_{i'_1,b_1} \hat \psi^{-}_{i_l,\eta_1} \right) \hat \psi^{-}_{i_{l-1},a_l} \ldots \hat \psi^{-}_{j,a_1}  \hat \psi^{-}_{1,b}. 
\end{align}
Using Eq.~\eqref{EQ:psi+psi-_string_cf_T=0}, we see that 
$\langle \hat \psi^{+}_{1,a_1} \hat T_{l,l'} \hat \psi^{-}_{1,a_1}\rangle$ and $\langle \hat T_{l,l'} \hat n_1 \rangle$ can only differ by an overall prefactor. In both cases, this prefactor evaluates to $\frac{\delta_{ab}}{m^{l+1}}$ upon contracting flavor indices and these contributions cancel. Therefore, Eq.~\eqref{EQ:outerstring_base_case_induction} simplifies to $
    \langle \mathcal{M}_1[\hat T_{l,l'}] \rangle = \langle \hat T_{l,l'} \rangle$. 
    
    Proceeding inductively for $n \geq 1$, we now consider $\langle \mathcal{M}_{i_1} [ \ldots \mathcal{M}_{i_n} [  \hat T_{l,l'}] \ldots ] \rangle$, where none of the distinct indices $i_1, \ldots , i_n$ appear in $\hat T_{l,l'}.$ Expanding each $\mathcal{M}$ and assuming the inductive hypothesis, we can ignore any term where $\mathcal{M}_i$ acts as the identity. So it suffices to consider the sum over all $2^{n}$ terms where each $\mathcal{M}_i$ acts as either $\sum_{\eta} \hat \psi^{+}_{i,\eta} [ \ \cdot \ ] \hat \psi^{-}_{i,\eta}$ or as $-\hat n_{i}$. Arguing as for the base case, it follows that under the expectation value, all these $2^n$ terms differ only in their signs, which sum to zero. Put differently, each of these terms can be viewed as one of the $2^n$ terms in the expansion of $\left( 1 + (-1)\right)^n = 0$. Setting $n=j-1$ yields Eq.~\eqref{EQ:assertion_T}.
\end{proof}

\subsection{Exact Calculation of $\langle \hat y^+_a(x+j) \hat y^-_b(j) \rangle_{T=0}$ \label{app:exact_spin_corrlns}}

We now use the results of Section \ref{app:bulk_limit_is_safe} to evaluate the exact, transverse, static spin correlation functions of the MM chains at zero temperature. 

\begin{theorem}
        Eq.~\eqref{EQ:y^p_y^m_cf} is true.
\end{theorem}
\begin{proof}
    We start from Eq.~\eqref{EQ:important_JW_string_property}. The strategy is straightforward: we evaluate the sum over all $3^{x-1}$ terms that appear on the right-hand side of Eq.~\eqref{EQ:important_JW_string_property} upon expressing each superoperator $\mathcal{M}_i[\cdot]$ as the sum of its constituents $\{\hat{\mathbbm{1}}, (- \hat{n}_i),\sum_{\eta_i}\hat{\psi}^{+}_{i,\eta_{i}} [ \cdot ]\, \hat{\psi}^{-}_{i,\eta_{i}}\}$. 
    
    First consider only the $2^{x-1}$ ``longest strings'', where no $\mathcal{M}_i$ acts as $\hat{\mathbbm{1}}$. Let $P = (j_1, j_2 ,\ldots j_{|P|})$ denote a subset of $\{j+1, \ldots, j+x-1 \}$ arranged in increasing order and $P'= (j'_1, j'_2 ,\ldots j'_{|P'|})$ its complement. Let $S$ denote the sum over all $2^{x-1}$ such terms, i.e.
    \begin{align}
\label{EQ:generic_longest_string_1}
    & S := \sum_{P} \left \langle \hat \psi^{+}_{j_1,a_{j_1}} \ldots \ \hat \psi^{+}_{j_{|P|}, a_{j_{|P|}}} \hat \psi^{+}_{j+x, a} \right. \nonumber \\
    & \left. \left( (-1)^{|P'|} \hat n_{j'_1} \hat n_{j'_2} \ldots \hat n_{j'_{|P'|}}\right) \hat \psi^{-}_{j_{|P|}, a_{j_{|P|}}} \ldots \hat \psi^{-}_{j_1,a_{j_1}} \hat \psi^{-}_{j,b} \right \rangle 
    \end{align}
    where twice repeated indices are summed over.
    Using Eq.~\eqref{EQ:n_product_normal_ordered} for the product of densities and the parastatistical commutation relations to move the $j+x$ index to the leftmost $\hat{\psi}^+$ operator yields an additional factor of $(-1)^{|P|}$, so that Eq.~\eqref{EQ:generic_longest_string_1} becomes
    \begin{align}
\label{EQ:generic_longest_string_2}
    & S = \sum_{P} (-1)^{|P'|+|P|} \left \langle \hat \psi^{+}_{j+x,a_{j_1}} \ldots \ \hat \psi^{+}_{j_{|P|-1}, a_{j_{|P|}}} \hat \psi^{+}_{j_{|P|}, a} \right. \nonumber \\
    & \left. \left( \hat \psi^{+}_{j'_1,a_{j'_1}} \ldots \hat \psi^{+}_{j'_{|P'|},a_{j'_{|P'|}}} \hat \psi^{-}_{j'_{|P'|},a_{j'_{|P'|}}} \ldots  \hat \psi^{-}_{j'_1,a_{j'_1}} \right) \right. \nonumber \\
    & \left. \hat \psi^{-}_{j_{|P|}, a_{j_{|P|}}} \ldots \hat \psi^{-}_{j_1,a_{j_1}} \hat \psi^{-}_{j,b} \right \rangle.
    \end{align}
    Note that $|P| + |P'| = x-1$. We next apply the parastatistical commutation relations again to (i) first order the indices $\{j+1,...,j+x-1\}$ in decreasing order for $\hat{\psi}^+$ operators and increasing order for $\hat{\psi}^-$ operators, which incurs no global sign (ii) next move the $j$ index on the rightmost $\hat{\psi}^-$ operator in Eq.~\eqref{EQ:generic_longest_string_2} all the way to the innermost  $\hat \psi^{-}$ operator, which incurs a global sign of $(-1)^{x-1}$. This perfectly cancels the sign in Eq.~\eqref{EQ:generic_longest_string_2} to yield 
    \begin{align}
        \label{EQ:generic_longest_string_3}
    & S = \sum_{P} \left \langle \hat \psi^{+}_{j+x,a_{j_1}} \hat \psi^{+}_{j+x-1,a_{j_2}} \ldots  \hat \psi^{+}_{j+|P'|+1, a} \right. \nonumber \\
    & \left. \left( \hat \psi^{+}_{j+|P'|,a_{j'_1}} \ldots \hat \psi^{+}_{j+1,a_{j'_{|P'|}}} \hat \psi^{-}_{j,a_{j'_{|P'|}}} \ldots  \hat \psi^{-}_{j+|P'|-1,a_{j'_1}} \right) \right. \nonumber \\
    & \left. \hat \psi^{-}_{j+|P'|, a_{j_{|P|}}} \ldots \hat \psi^{-}_{j+x-2, a_{j_1}} \hat \psi^{-}_{j+x-1,b} \right \rangle~.
    \end{align}
   Now we apply Eq.~\eqref{EQ:psi+psi-_string_cf_T=0} to simplify Eq.~\eqref{EQ:generic_longest_string_3} to: 
    \begin{align}
        \label{EQ:generic_longest_string_4}
    &S = \sum_{P} \left( \frac{\delta_{ab}}{m^{|P|+1}} \right) S_{\text{F}}[P]~,
    \end{align}
     where ``$S_{\text{F}}[P]$" denotes the part of the summand in Eq.~\eqref{EQ:generic_longest_string_3} that is independent of the flavor indices in Eq.~\eqref{EQ:psi+psi-_string_cf_T=0} and therefore corresponds to the contribution that would arise for spinless fermions $m=1$. By Eq.~\eqref{EQ:generic_longest_string_3}, $S_{\text{F}}[P]$ is independent of the particular ordering of flavor indices implied by $P$ and therefore factors out of the sum in Eq.~\eqref{EQ:generic_longest_string_4}: 
    \begin{equation}
        \label{EQ:prefactor_sum_y+y-}
        S = \left( \sum_{P} \frac{\delta_{ab}}{m^{|P|+1}} \right) S_{\text{F}} = \frac{\delta_{ab}}{m+1} \left( \frac{m+1}{m} \right)^{x} S_{\text{F}}
    \end{equation}
by the binomial theorem. Finally, by Eq.~\eqref{EQ:psi+psi-_string_cf_T=0}, $S_{\text{F}}$ may be evaluated using Wick's theorem for fermions. Letting ${G(x,y) :=\sum_{k<k_F} \left( \frac{2}{N+1} \right) \sin(kx) \sin(ky)}$ denote the relevant Green's function, we can write Eq.~\eqref{EQ:prefactor_sum_y+y-} explicitly as
\begin{align}
&S = 
\frac{\delta_{a b}}{m+1} \times \nonumber \\
& \det \begin{bmatrix}
\frac{m+1}{m}G(j,j+1) & \cdots & \frac{m+1}{m}G(j,j+x) \\
\frac{m+1}{m}G(j+1,j+1) & \cdots & \frac{m+1}{m}G(j+1,j+x) \\
\vdots & \ddots & \vdots \\
\frac{m+1}{m} G(j+x-1,j+1) & \cdots & \frac{m+1}{m}G(j+x-1,j+x)  
\end{bmatrix}. \label{EQ:longest_string_static_ypym}
\end{align}

To include all the other strings, for which one or more $\mathcal{M}_i$ acts as the identity, note that they are all given by an analogous determinant to Eq.~\eqref{EQ:longest_string_static_ypym}, except that we omit all rows and columns where the index $i$ occurs. By the properties of determinants, summing all such contributions is equivalent to adding $-1$ to every entry in the lower-left diagonal of Eq.~\eqref{EQ:longest_string_static_ypym}, i.e. the diagonal with entries of the form $\frac{m+1}{m}G(y,y)~.$ This is consistent with our definition of $g_m(x,y)$ in Eq.~\eqref{EQ:g_definition}.
\end{proof}

\section{Constructive bosonization for paraparticles} \label{app:constructive_bosonization}
This Appendix provides a justification for the bosonized expression for $\hat{\psi}^{-}_{s,\eta}(x)$ Eq.~\eqref{EQ:psi^-(x)_operator_identity} using the results of Section \ref{sec:bosonization} up to Eq.~\eqref{EQ:F_eta_time_evolution}. The argument closely follows the standard fermionic derivation in Ref. \cite{constructive_bosonization}, with slight differences owing to the non-unitarity of the paraparticle Klein factors (specifically, it is easier in the present case to bosonize $\hat{\psi}^+_{s,\eta}(x)$ first).

The first step is to establish that the paraparticle field operators $\hat{\psi}_{s,\eta}^{+}(x)$ act on particle-hole vacua $\ket{\vec{a}} := \ket{\{a_{L,n_L},\ldots\},\{a_{R,n_R},\ldots\}}$ to yield bosonic coherent states. To show this, define $\alpha_{q,s}(x) := \frac{i}{\sqrt{n_q}} e^{isqx}$. From the definitions of the bosonic operators in Eqs.~\eqref{EQ:bosonic_excitation_dagger} and \eqref{EQ:bosonic_excitation}, it follows that
\begin{align}
& \label{EQ:b_psi_commutn}
    [ \hat{b}_{q,s'} , \hat \psi^{+}_{s,\eta}(x) ] = -\delta_{s,s'} \alpha_{q,s}(x) \hat \psi^{+}_{s,\eta}(x), \\
    & \label{EQ:bdag_psi_commutn} [ \hat{b}^{\dagger}_{q,s'} , \hat \psi^{+}_{s,\eta}(x) ] = -\delta_{s,s'} \alpha^*_{q,s}(x) \hat{\psi}^{+}_{s,\eta}(x),
\end{align}
which in turn implies that 
\begin{align}
\hat{b}_{q,s'} (\hat{\psi}^{+}_{s,\eta}(x) \ket{\vec{a}}) =  -\delta_{s,s'} \alpha_{q,s}(x) \ (\hat{\psi}^{-}_{s,\eta}(x) \ket{\vec{a}}),
\end{align}
i.e. that $\hat{\psi}^{+}_{s,\eta}(x) \ket{\vec{a}}$ is a simultaneous eigenstate of each bosonic annihilation operator $\hat{b}_{q,s}$, and therefore a bosonic coherent state. 

It follows in particular that $\hat{\psi}^+_{s,\eta}$ acts on any particle-hole vacuum by (i) increasing the paraparticle number by one in the appropriate sector $s=L/R$ and (ii) creating a bosonic coherent state specified by $-\alpha_{q,s}(x)$. Thus we can write
\begin{align}
\hat{\psi}^{+}_{s,\eta}(x) \ket{ \vec{a}}=e^{i\hat{\varphi}^\dagger_s(x)}\hat{F}^\dagger_{s,\eta}\hat{C}_{s,\eta}\ket{\vec{a}},
\end{align}
where $\hat{C}_{s,\eta}$ is an operator that is to be determined and diagonal in the paraparticle occupation number basis defined by $(\hat{N}_L,\hat{N}_R)$, and we have written the exponent creating the coherent state in terms of the bosonic field operators Eq.~\eqref{EQ:phi_R/L_defn} as $-\sum_{q>0}\alpha_{q,s}(x)\hat{b}_{q,s}^\dagger =i\hat{\varphi}^{\dagger}_s(x)$. It follows by Eqs.~\eqref{EQ:klein_comutes_with_bosons} and \eqref{EQ:FF_dag} that the eigenvalues of $\hat{C}_{s,\eta}$ are given by
\begin{align}
C_{s,\eta}(n_L,n_R) =\bra{\vec{a}} \hat{F}_{s,\eta}\hat{\psi}^+_{s,\eta}(x) \ket{\vec{a}}. 
\end{align}
We can evaluate this matrix element directly using the mode expansion of $\hat{\psi}_{s,\eta}^+$ and the microscopic definition of the Klein factors Eqs. \eqref{EQ:klein_L_action} and \eqref{EQ:klein_R_action}. In particular, the action of $\hat{F}_{s,\eta}$ picks out the mode $\frac{1}{\sqrt{L}} e^{isp_{n_s+1}x}\hat{\psi}^+_{p_{n_s+1,s,\eta}}$ yielding $C_{s,\eta}(n_L,n_R) = \frac{1}{\sqrt{L}} e^{is\left(\frac{2\pi}{L}\right)(n_s+1/2)x}$, so that as an operator,
\begin{equation}
\hat{C}_{s,\eta} = \frac{1}{\sqrt{L}} e^{is\left(\frac{2\pi}{L}\right)\left(\hat{N}_s+\frac{1}{2}\right)x}.
\end{equation}
To obtain the generalization to the full bosonized Hilbert space $\mathcal{H}_{\mathrm{B}}$, note that the commutation relation Eq.~\eqref{EQ:bdag_psi_commutn} implies that~\cite{constructive_bosonization}
\begin{align}
\nonumber
\hat{\psi}_{s,\eta}^+(x) f(\{b_{q,s'}^\dagger\}) &=  f(\{b_{q,s'}^\dagger+\alpha^*_{q,s}(x)\delta_{ss'}\})\hat{\psi}_{s,\eta}^+
\end{align}
for all analytic functions $f$, while the bosonic algebra and the fact that $\sum_{q>0}\alpha_{q,s}^*(x)\hat{b}_{q,s} = i\hat{\varphi}_s(x)$ yield
\begin{equation}
\label{eq:cohdisplacement}
f(\{b_{q,s'}^\dagger+\alpha^*_{q,s}(x)\delta_{ss'}\})
= e^{i\hat{\varphi}_s(x)}  f(\{b_{q,s'}^\dagger\}) e^{-i\hat{\varphi}_s(x)}.
\end{equation}
Writing a generic basis state of $\mathcal{H}_{\mathrm{B}}$ as $f(\{b_{q,s'}^\dagger\})\ket{\vec{a}}$, it follows that
\begin{align}
\nonumber
&\hat{\psi}_{s,\eta}^+(x) f(\{b_{q,s'}^\dagger\})\ket{\vec{a}}\\
\nonumber
&= f(\{b_{q,s'}^\dagger+\alpha^*_{q,s}(x)\delta_{ss'}\})\hat{\psi}_{s,\eta}^+(x) \ket{\vec{a}} 
\\
\nonumber
&= \frac{1}{\sqrt{L}} f(\{b_{q,s'}^\dagger+\alpha^*_{q,s}(x)\delta_{ss'}\})e^{i\hat{\varphi}^\dagger_s(x)} \hat{F}^\dagger_{s,\eta}  e^{is\left(\frac{2\pi}{L}\right)\left(\hat{N}_s+\frac{1}{2}\right)x}\ket{\vec{a}} \\
\nonumber
&=\frac{1}{\sqrt{L}}e^{i\hat{\varphi}^\dagger_s(x)} f(\{b_{q,s'}^\dagger+\alpha^*_{q,s}(x)\delta_{ss'}\}) e^{is\left(\frac{2\pi}{L}\right)\left(\hat{N}_s-\frac{1}{2}\right)x} \hat{F}^\dagger_{s,\eta}  \ket{\vec{a}} \\
&= \frac{1}{\sqrt{L}}e^{i\hat{\varphi}^\dagger_s(x)} e^{i\hat{\varphi}_s(x)} e^{is\left(\frac{2\pi}{L}\right)\left(\hat{N}_s-\frac{1}{2}\right)x} \hat{F}^\dagger_{s,\eta}  f(\{b_{q,s'}^\dagger\}) \ket{\vec{a}}, 
\end{align}
where to obtain the last line we used Eqs.~\eqref{eq:cohdisplacement},~\eqref{EQ:bosonic_CRs_5},~\eqref{EQ:klein_comutes_with_bosons} and the fact that $\ket{\vec{a}}$ is a bosonic vacuum state. Since these states span the Hilbert space, the action of $\hat{\psi}^+_{s,\eta}(x)$ on the entire Hilbert space is uniquely determined to be
\begin{equation}
\hat{\psi}_{s,\eta}^+(x)=\frac{1}{\sqrt{L}}e^{i\hat{\varphi}^\dagger_s(x)} e^{i\hat{\varphi}_s(x)} e^{is\left(\frac{2\pi}{L}\right)\left(\hat{N}_s-\frac{1}{2}\right)x} \hat{F}^\dagger_{s,\eta}, 
\end{equation}
whence it follows that
\begin{equation}
\hat{\psi}_{s,\eta}^-(x)=\frac{1}{\sqrt{L}}\hat{F}_{s,\eta} e^{-is\left(\frac{2\pi}{L}\right)\left(\hat{N}_s-\frac{1}{2}\right)x} e^{-i\hat{\varphi}^\dagger_s(x)} e^{-i\hat{\varphi}_s(x)}.
\end{equation}
This completes the constructive bosonization of the paraparticle field operators.


Following the convention for fermions~\cite{constructive_bosonization}, we introduce a non-zero regulator $a>0$ in Eq.~\eqref{EQ:phi_R/L_defn} to
write this in non-normal-ordered form, since the bosonic commutation relations imply that 
\begin{align}
\nonumber 
[\hat{\varphi}^\dagger_s(x),\hat{\varphi}_s(y)] &= \log{\left(1-e^{\frac{2\pi}{L}(is(x-y)-a)}\right)}.
\end{align}
It follows by the Baker-Campbell-Hausdorff formula that 
\begin{align}
\nonumber
e^{-i\hat{\varphi}^\dagger_s(x)} e^{-i\hat{\varphi}_s(x)} &= e^{-\hat{\phi}_s(x)} e^{-[\hat{\varphi}_s^\dagger(x),\hat{\varphi}_s(x)]}  \\
&\sim \sqrt{\frac{L}{2\pi a}}e^{-\hat{\phi}_s(x)}
\end{align}
as $a \to 0$ and consequently that
\begin{equation}
\hat{\psi}_{s,\eta}^-(x)=\frac{1}{\sqrt{2\pi a}}\hat{F}_{s,\eta} e^{-is\left(\frac{2\pi}{L}\right)\left(\hat{N}_s-\frac{1}{2}\right)x} e^{-i\hat{\phi}_s(x)}.
\end{equation}

\section{Two-point functions for the chiral paraparticle Luttinger model
\label{app:green_function_calcs}}

In this Appendix, we compute two-point functions for the chiral paraparticle Luttinger model Eq.~\eqref{eq:CPL} directly, as a consistency check on our bosonization approach. As in the main text, we focus on right-movers and suppress the subscript $R$. The calculation mirrors the fermionic case discussed in Appendix H.2.a of Ref.~\cite{constructive_bosonization}. Our goal is to compute the two-point correlation functions $\langle \hat \psi_{\eta}^-(\tau,x) \hat \psi_{\eta'}^+(0,0) \rangle_{\beta}$ at non-zero temperature $\beta < \infty$ and in the infinite-system limit $L \to \infty$. For simplicity of exposition, we fix $x,\tau > 0$; the generalization to other quadrants is straightforward~\cite{constructive_bosonization}.

We first note that just as for fermions~\cite{Wang2025}, paraparticle operators evolve under Eq.~\eqref{eq:CPL} as
\begin{equation}
e^{\tau\hat{H}_{\mathrm{CPL}}} \hat{\psi}^-_{k,\eta} e^{-\tau\hat{H}_{\mathrm{CPL}}} = e^{-v_F k\tau} \hat{\psi}^-_{k,\eta}.
\end{equation}
Expanding in Fourier modes, this yields
\begin{align}
\label{eq:pp2ptFourier}
\langle \hat \psi_{\eta}^-(\tau,x) \hat \psi_{\eta'}^+(0,0) \rangle_{\beta} = \frac{1}{L} \sum_{k,k'} e^{-i k x} e^{-v_F k\tau} \langle\hat \psi^{-}_{k,\eta} \hat \psi^{+}_{k',\eta'} \rangle_{\beta}.
\end{align}
We find that these thermal expectation values 
\begin{equation}
\label{EQ:free_ex.3_para_level_statistics}
    \langle \hat \psi^{-}_{k,\eta} \hat \psi^{+}_{k',\eta'} \rangle_{\beta} = \frac{\delta_{\eta,\eta'} \delta_{k,k'}}{1 + m e^{- \beta v_Fk}}.
\end{equation}
Letting the cutoff $\Lambda \to \infty$ and the system size $L \to \infty$, we can replace the sum in Eq.~\eqref{eq:pp2ptFourier} by an integral
\begin{align}
    \label{EQ:psi-psi+_microscopic_integral_1}
    & \langle \hat \psi_{\eta}^-(\tau,x) \hat \psi_{\eta'}^+(0,0) \rangle_{\beta} = \delta_{\eta,\eta'}\int_{-\infty}^{\infty} \frac{dk}{2\pi} ~ \frac{e^{-(i x + v_F \tau)k }} {1 + m e^{- \beta v_F k}}.
\end{align}
This integrand has a line of simple poles along the line $\mathrm{Re}[k] =\frac{\log{m}}{\beta v_F}$, at $\beta v_F k_n = \log(m) + i(2n - 1) \pi$ for $n \in \mathbb{Z}$. Since $x>0$ by assumption, we can close the contour in the lower-half plane. The only poles that contribute are $\{k_n\}_{n \leq 0}$, each of which has residue $\frac{e^{-(ix+v_F\tau)k_n}}{\beta v_F}$, yielding
\begin{align}
\nonumber
&\int_{-\infty}^{\infty} \frac{dk}{2\pi} ~ \frac{e^{-(i x + v_F \tau)k }} {1 + m e^{- \beta v_F k}} = -\frac{i}{\beta v_F} \sum_{n \leq 0}  e^{-(ix+v_F\tau)k_n}\\
\nonumber
&= -\frac{i}{\beta v_F} e^{-\frac{\log{m}}{\beta v_F}(ix+v_F\tau)} \sum_{n\geq 0} e^{-\frac{2\pi}{\beta v_F}(x-iv_F\tau)(n+1/2)}
\\
&= \frac{1}{2\beta v_F} \frac{e^{-\frac{\log{m}}{\beta v_F}(ix+v_F\tau)}}{\sin{\left(\frac{\pi}{\beta v_F}(ix+v_F\tau)\right)}},
\end{align}
which differs from the usual free-fermion result by the oscillatory factor in the numerator, which results from the non-zero real parts of the poles when the number of paraparticle flavors $m \geq 2$. Thus
 \begin{equation}
\label{EQ:final_green_function_ex.3_bosonization_microscopic}
    \langle \hat \psi_{\eta}^{-}(x,\tau) \hat \psi_{\eta'}^{+}(0,0) \rangle = \frac{\delta_{\eta,\eta'}}{2\beta v_F} \frac{e^{- \frac{\log(m)}{\beta v_F} \left( ix + v_F \tau \right) }}{ \sin \left( \frac{\pi}{\beta v_F}(ix+v_F \tau) \right)}
 \end{equation}
which Eq.~\eqref{EQ:final_green_function_ex.3_bosonization} recovers in the limit that the cutoff for the bosonic theory $a \to 0^+$.

\bibliography{para}

\end{document}